\pdfoutput=1
\documentclass[11pt,twoside]{article}

\usepackage{utopia}
\usepackage[utf8]{inputenc}

\usepackage{amsmath}
\usepackage{amsthm}
\usepackage{amssymb}
\usepackage[dvipsnames]{xcolor}
\usepackage{graphicx}
\usepackage{booktabs}
\usepackage{tabularx}
\usepackage[font=small,position=bottom]{caption}
\definecolor{ultramarine}{rgb}{0.07, 0.04, 0.56}
\definecolor{darkspringgreen}{rgb}{0.09, 0.45, 0.27}

\usepackage{geometry}
\usepackage{setspace}
\usepackage{sectsty}
\sectionfont{\color{ultramarine}}
\subsectionfont{\color{ultramarine}}

\usepackage{fancyhdr}
\usepackage[authoryear]{natbib}
\usepackage[pdfusetitle,
 bookmarks=true,bookmarksnumbered=false,bookmarksopen=false,
 breaklinks=false,pdfborder={0 0 1},backref=false,colorlinks=true]
 {hyperref}
\hypersetup{
 urlcolor=ultramarine, citecolor=ultramarine, linkcolor=ultramarine}

\theoremstyle{plain}
\newtheorem{prop}{Proposition}
\theoremstyle{remark}
\newtheorem{rem}{Remark}

\begin{document}
\title{\textbf{\textcolor{ultramarine}{Robust inference for
dynamic causal analysis:}}\\
\textbf{\textcolor{ultramarine}{\Large A Bayesian approach
to weak instruments in macroeconomics\thanks{We thank Aaron Amburgey for outstanding research assistance. The views
expressed here are those of the authors and do not necessarily represent
those of the European Central Bank or the Eurosystem.}}}}
\author{     Domenico Giannone\thanks{Johns Hopkins University, CEPR and NBER}       
        Michele Lenza\thanks{European Central Bank and CEPR}       
        Giorgio E. Primiceri\thanks{Northwestern University, CEPR and NBER}\bigskip{}
\bigskip{}
}
\date{{\normalsize December 2026}\vspace{-1cm}
}

\maketitle
\textcolor{ultramarine}{\begin{abstract} \textcolor{black}{We develop Bayesian methods for inference on the dynamic effects of structural shocks identified with external instruments. Our approach relies on a prior that is agnostic about instrument strength, so that posterior uncertainty appropriately reflects weak identification, a common problem in macroeconomics. We show how to implement this approach in local projections and structural vector autoregressions.} \end{abstract}}

\thispagestyle{empty}

\section{Introduction}

This paper studies Bayesian inference in dynamic causal models identified
using external instruments. We propose a prior that delivers robust
inference under weak identification, a recurring challenge with external
proxies. We then implement it in structural vector autoregressions
(SVARs) and local projections (LPs), the two leading frameworks for
estimating impulse responses.

Dynamic causal analysis aims to estimate the effects of unexpected
shocks or policy interventions over time. In macroeconometrics, this
task is typically carried out with SVARs or LPs, introduced by \citet{Sims1980}
and \citet{Jorda2005}, respectively. Although these two approaches
target the same impulse responses \citep{PlagborgMollerWolf2021},
they estimate them differently. SVARs identify the impact response
and propagate it to longer horizons using the estimated dynamics of
the system. LPs, instead, estimate the response at each horizon directly,
without imposing a common dynamic structure across horizons. In both
cases, estimating these effects requires isolating the shock of interest
from other sources of variation. Traditionally, this has been achieved
through restrictions on the system itself, with varying degrees of
support from economic theory (see \citealp{Ramey2016,KilianLutkepohl2017,Hamilton2026}).
More recently, however, following \citet{StockWatson2012} and \citet{MertensRavn2013},
the use of external instruments has become common. With such instruments,
both SVARs and LPs have the structure of instrumental-variable (IV)
regressions on forecast errors, hence the names SVAR-IV and LP-IV
\citep{StockWatson2018}. For example, one can estimate the effects
of monetary policy shocks on GDP by regressing its forecast error
on that of the federal funds rate, using a proxy for monetary policy
shocks as an instrument. The same strategy is now used to identify
the effects of many other shocks, including oil supply, tax, government
spending, and tariff shocks, with proxies constructed from high-frequency
data or narrative evidence.

External instruments, however, are often weak: They explain so little
of the forecast error in the instrumented variable, such as the federal
funds rate in our previous example, that conventional inference becomes
unreliable \citep{NelsonStartz1990b,StaigerStock1997}. High-frequency
surprises illustrate why this problem is so common. They are measured
as changes in asset prices within narrow windows around specific announcements.
Because other shocks are unlikely to occur within these windows, these
surprises are among the most credible and widely used instruments
in macroeconomics (see the survey by \citealp{GurkaynakSwansonWright2026}).
But in a month with twenty trading days and one announcement, a full-day
window covers only 5 percent of trading time, and a half-hour window
less than 0.5 percent. In a monthly or quarterly model, news arriving
outside the window can therefore dominate the forecast error in the
instrumented variable, so that even an accurate measure of the shock
can be a weak instrument. In other words, exogeneity can come at the
cost of relevance.

A common response to this problem is to pretest for instrument strength
using the first-stage $F$-statistic. This practice, however, has
several limitations. First, it is hard to tell when the instruments
are strong enough for conventional inference to be reliable. The familiar
rule of thumb requires an $F$-statistic above 10 \citep{StaigerStock1997},
but the appropriate threshold can be much higher under heteroskedasticity
\citep{MontielOleaPflueger2013} or in dynamic settings, and prohibitively
high when many impulse responses are considered jointly \citep{LewisMertens2026}.
Second, reporting only results that pass the test introduces bias
and size distortions, because it favors samples in which weak instruments
appear strong simply by chance (\citealp{ASS2019,AngristKolesar2024};
see \citealp{CavaliereFanelliGeorgiev2025}, for a diagnostic test
that avoids these distortions when the instruments are strong). Finally,
a failed pretest does not indicate how to proceed. Better proxies
for macroeconomic shocks are hard to come by, and some questions,
such as how monetary policy affects the economy, are too important
to set aside. In practice, many influential studies report weak first
stages but rely on conventional inference anyway.

A better solution is robust inference, that is, inference that remains
reliable whether the instruments are strong or weak \citep{ASS2019,MontielOleaStockWatson2021}.
\citet*[hereafter GLP]{GLP2026} show that such robustness is conceptually
simple to achieve in a Bayesian context: It requires a prior that
is agnostic about instrument strength, and thus lets the data speak
about it. A flat prior on the first-stage coefficients does not, in
general, satisfy this requirement. Instead, GLP propose a prior that
is flat on the concentration parameter, the key nuisance parameter
measuring instrument strength. The resulting posterior adapts to the
strength of the instruments, without the need for pretesting. When
the instruments are strong, the data pin down the first stage and
the posterior is approximately normal, so robustness comes at little
cost. When they are weak, uncertainty about the first stage carries
over to the effects of interest, whose posterior can be far from normal,
with fat tails and wide credible intervals, as it should be.

\subsection{Contribution}

Dynamic causal analysis, however, raises challenges that are absent
from the canonical IV model studied by GLP. Addressing these challenges
is the focus of the three methodological contributions of this paper:
\begin{enumerate}
\item We propose a weak-instrument-robust (WIR) prior for dynamic causal
models, and extend it to multiple outcomes.
\item We develop a pseudo-posterior approach that accommodates serially
correlated, heteroskedastic, and non-Gaussian errors.
\item We map the WIR prior into alternative SVAR-IV representations---including
the internal-instrument VAR of \citet{PlagborgMollerWolf2021}---and
introduce a SVAR-IV representation that makes exact Bayesian inference
straightforward.
\end{enumerate}
The extension to multiple outcomes is necessary because SVARs, unlike
LPs, estimate the impact responses of all variables jointly. With
more than one outcome, combining flat priors on the concentration
parameter and on the effects of interest would lead to a posterior
that piles up on irrelevant instruments, regardless of what the data
say. Our prior corrects for this effect and coincides with that of
GLP when there is a single outcome, as in LP-IV.

The pseudo-posterior is needed because LP errors are generally serially
correlated at horizons beyond impact, and because proxies based on
announcements can give rise to heteroskedasticity in both LPs and
SVARs. In the spirit of \citet{Kim2002}, \citet{ChernozhukovHong2003}
and \citet{Muller2013}, we construct a pseudo-likelihood using a
large-sample approximation of the distribution of statistics that
are sufficient under more restrictive assumptions. We then combine
this pseudo-likelihood with the WIR prior to obtain robust Bayesian
inference. Since the approximation applies to these statistics rather
than to the structural coefficients, it remains valid even when identification
is weak. \citet{AndrewsMikusheva2022} obtain the same Gaussian approximation
as the limit experiment of weakly identified GMM and study optimal
decision rules in it, as \citet{Chamberlain2007} does in the Gaussian
model with known covariance.

Finally, SVAR-IV admits several representations, and the choice among
them matters for prior specification and posterior computation. Our
proposed representation allows exact Bayesian inference in two independent
steps: estimating a standard VAR for the macroeconomic variables and
regressing the proxies on these variables and their lags. In the second
step, we apply the WIR prior; when the first step uses a standard
conjugate VAR prior, such as the Minnesota prior, both steps can be
sampled directly without Markov chain Monte Carlo.

Although Bayesian inference conditions on the observed data and is
not designed to provide repeated-sample guarantees, we evaluate its
frequentist properties using data simulated from the DSGE model of
the U.S. economy estimated by \citet{GiannonePrimiceri2026}. With
weak proxies, our credible intervals are considerably shorter than
Anderson--Rubin (AR) confidence sets, while achieving similar or
higher coverage in most cases. Beyond being competitive in repeated
samples, our approach offers three advantages over robust frequentist
methods. First, it fits naturally into the Bayesian framework that
is increasingly popular in dynamic causal analysis---especially in
large models, where shrinkage is essential (e.g. \citealp{DoanLittermanSims1984,Karlsson2013,BanburaGiannoneReichlin2010,GLP2015}).
Second, unlike AR inference---which is well known to lose power as
the number of instruments grows---our approach remains effective
with multiple proxies. As shown by GLP, credible intervals based on
the WIR prior closely resemble those obtained by inverting the conditional
likelihood ratio (CLR) test of \citet{Moreira2003}, which is optimal
with multiple instruments under i.i.d. errors. Unlike our pseudo-posterior
approach, however, CLR has no consensus extension to the heteroskedastic
or autocorrelated errors typical of dynamic settings \citep{ASS2019}.
Third, the results have a direct interpretation: The posterior summarizes
how plausible different values of the effects are given the data at
hand. AR sets, instead, must guarantee repeated-sample coverage across
all parameter values, however implausible, which requires them to
be unbounded with positive probability \citep{Dufour1997}.

In our simulations, instrument strength adds an interesting dimension
to the comparison between LPs and VARs. With strong instruments, LP-IV
has lower bias at long horizons and VAR-based inference tends to undercover
at horizons beyond the lag length, consistent with \citet{LiPlagborgMollerWolf2024}
and \citet{MontielOleaPlagborgMollerQianWolf2026ECTA}. As instruments
weaken, however, this advantage disappears, while estimating each
horizon separately using the same weak first stage becomes increasingly
costly in terms of precision. \citet{LewisMertens2026} reach a similar
ranking based on the bias of the mode. Conventional two-stage least
squares (TSLS) intervals perform relatively well, because endogeneity
is not extreme in our simulations, except for output. They undercover
substantially only on impact and with very weak instruments, consistent
with \citet{AngristKolesar2024}. The most serious failure arises
when uncertainty about the first stage is ignored altogether. Plug-in
intervals that treat the first stage as known exhibit the most severe
undercoverage.

We illustrate the usefulness of our approach in two empirical applications,
studying the effects of oil supply news and monetary policy shocks
on the U.S. economy. The proxy for oil supply news shocks of \citet{Kanzig2021}
is a borderline case of instrument strength: Its conventional first-stage
$F$-statistic of 21.9 is well above the rule of thumb of 10, but
its heteroskedasticity-robust counterpart of 10.3 is well below the
threshold of 23.1 in \citet{MontielOleaPflueger2013}. In this application,
our robust Bayesian approach produces impulse responses and credible
intervals very similar to those obtained with conventional frequentist
SVAR-IV inference, using the moving block bootstrap of \citet{JentschLunsford2019}.
The AR confidence sets are also similar. The proxy for monetary policy
shocks of \citet{BauerSwanson2023}, however, is considerably weaker,
with conventional and heteroskedasticity-robust $F$-statistics in
our first stage of 6.4 and 4.0, respectively. Nevertheless, our robust
approach provides evidence of a contraction in industrial production
and a decline in prices in response to a contractionary monetary policy
shock. In the reported SVAR-IV comparison, the AR confidence sets
are 1.7 to 2.9 times as wide as the WIR Bayesian credible intervals.
Finally, in both applications, LP-IV impulse responses are substantially
more erratic than their SVAR-IV counterparts, with considerably wider
intervals across all inference methods.

\subsection{An overview of the related literature}

Our work contributes to a relatively young literature on inference
with external instruments in macroeconomics. SVAR-IV models were introduced
by \citet{Stock2008}. On the frequentist side, \citet{JentschLunsford2019}
propose a bootstrap procedure that is valid when the instruments are
strong, and \citet*{MontielOleaStockWatson2021} develop AR confidence
sets that remain valid with weak instruments. On the Bayesian side,
\citet{CaldaraHerbst2019} and \citet*{AriasRubioRamirezWaggoner2021}
develop posterior samplers for proxy SVARs and allow researchers to
impose a priori that the proxy is relevant. The former do so by limiting
the size of its measurement error; the latter, by bounding its correlation
with the shock of interest away from zero.

LPs with external instruments (LP-IV) were introduced by \citet*{JordaSchularickTaylor2015}
and \citet{RameyZubairy2018}. \citet{StockWatson2018} lay out their
econometric theory, and discuss how to proceed when the instruments
are weak. Bayesian work on LPs, instead, has mostly focused on improving
the precision of the estimates with an observed shock or a perfect
proxy. \citet{Tanaka2020} smooths the responses across horizons through
the prior, as \citet{BarnichonBrownlees2019} do with penalized splines.
\citet*{FerreiraMirandaAgrippinoRicco2025} shrink the LP coefficients
toward those of an iterated VAR, and extend the method to other priors.
They correct the posterior variance for serial correlation, following
\citet{Muller2013}. A few papers consider instruments explicitly.
\citet*{HuberMatthesPfarrhofer2024} treat the proxy as a noisy measure
of a latent shock, with an informative prior on its measurement error
as in \citet{CaldaraHerbst2019}, and estimate the responses at all
horizons jointly. Following \citet{ChernozhukovHong2003}, \citet{Tanaka2026}
uses a GMM-based quasi-posterior to smooth LP-IV responses across
horizons; the Gaussian approximation is assumed for structural coefficients,
which is accurate only if instruments are strong. \citet{JavedMorley2026}
combine a prior on the shape of the responses with an informative
prior on the impact of their proxy on the policy rate, to avoid normalizing
by values close to zero. None of these papers, for either SVARs or
LPs, studies how to choose the prior so that inference is robust to
weak instruments. We address this question by building on Bayesian
work on weakly identified IV models (\citealp{ChaoPhillips1998,KleibergenZivot2003};
\citealp*{HoogerheideKleibergenVanDijk2007}) and, in particular,
on GLP.

\subsection{The outline of the paper}

The structure of the paper is as follows. Section \ref{sec:General-model}
lays out a general model and derives its LP-IV and SVAR-IV representations.
Section \ref{sec:WIRprior} introduces the weak-instrument-robust
prior. Sections \ref{sec:Robust-LP-IV} and \ref{sec:SVAR-IV} develop
robust Bayesian inference for LP-IV and for SVAR-IV. Section \ref{sec:Simulation-evidence}
compares the repeated-sample properties of the robust Bayesian methods
with those of the frequentist procedures in simulations based on a
realistic data-generating process. Section \ref{sec:Empirical-applications}
presents the two empirical applications, to oil supply news and monetary
policy shocks. Section \ref{sec:Concluding-remarks} concludes. The
appendix contains the derivations, the computational details, and
additional simulation results.

\section{A general model\label{sec:General-model}}

This section presents a general model in which proxies help identify
the impulse responses to a structural shock. We show that these responses
correspond to IV coefficients, and that LP-IV and SVAR-IV are two
approaches to estimating them.

Let $y_{t}$ be an $n\times1$ vector of macroeconomic variables.
We assume that its forecast error at horizon $h$ admits the representation
\begin{equation}
y_{t+h}-y^{*}_{t+h\mid t-1}=\sum^{h}_{s=0}\Theta_{s}\varepsilon_{t+h-s},\qquad h=0,1,2,\ldots,\label{eq:MAy}
\end{equation}
where $\varepsilon_{t}$ is a $q\times1$ vector of serially and mutually
uncorrelated structural shocks with unit variance, and the $n\times q$
matrix $\Theta_{s}$ collects their effects after $s$ periods. In
\eqref{eq:MAy}, $y^{*}_{t+h\mid t-1}$ denotes the optimal linear
forecast of $y_{t+h}$ based on information available at time $t-1$,
including all past structural shocks. The star distinguishes this
theoretical forecast from the feasible forecast based only on observable
variables, which we introduce below.

We order the shock of interest first and partition the vector of structural
shocks as $\varepsilon_{t}=(\varepsilon_{1,t},\varepsilon_{2,t}')'$,
where $\varepsilon_{2,t}$ collects the remaining $q-1$ shocks. Our
object of interest is the effect of $\varepsilon_{1,t}$ on $y_{t+h}$,
normalized so that the first variable in $y_{t}$ responds by one
unit on impact. Assuming $[\Theta_{0}]_{1,1}\ne0$, the normalized
impulse response is 
\[
\theta_{h}=\frac{[\Theta_{h}]_{:,1}}{[\Theta_{0}]_{1,1}},\qquad h=0,1,2,\ldots,
\]
where $[\Theta_{h}]_{:,1}$ is the first column of $\Theta_{h}$.
We denote the $i$-th element of $\theta_{h}$ by $\theta_{i,h}$,
so that $\theta_{1,0}=1$ by construction.

Estimating $\theta_{h}$ requires isolating the shock of interest
from other sources of variation. Traditionally, this has been achieved
through restrictions on the system itself, such as requiring certain
variables to enter some equations but not others. More recently, however,
the use of external proxies has become common. If these proxies are
correlated with the shock of interest but orthogonal to other structural
shocks, they can be used as instrumental variables.

More formally, suppose that we observe a $k\times1$ vector of proxies,
$z_{t}$. Let $x_{t-1}$ collect a constant and $p$ lags of $z_{t}$
and $y_{t}$, and let $\zeta_{t}=z_{t}-z_{t\mid t-1}$ denote the
innovations in the proxies, where $z_{t\mid t-1}$ is the linear projection
of $z_{t}$ on $x_{t-1}$. We assume that these innovations satisfy
the three conditions of \citet{StockWatson2018} for LP-IV with control
variables (which here are the elements of $x_{t-1}$):
\begin{align}
\mathbb{E}[\zeta_{t}\varepsilon_{1,t}] & =\alpha\ne0 &  & \text{(relevance)},\label{eq:relevance}\\
\mathbb{E}[\zeta_{t}\varepsilon_{2,t}'] & =0 &  & \text{(contemporaneous exogeneity)},\label{eq:exogeneity}\\
\mathbb{E}[\zeta_{t}\varepsilon_{s}'] & =0\quad\text{for all }s\ne t &  & \text{(lead--lag exogeneity)}.\label{eq:leadlag}
\end{align}
In \eqref{eq:leadlag}, orthogonality to future shocks is natural,
since these shocks are unanticipated and $z_{t}$ is observed at time
$t$. Orthogonality to past shocks is more restrictive: It requires
that they have no predictive power for $z_{t}$ beyond $x_{t-1}$.
To help ensure that this assumption holds, the proxies can be pre-cleaned,
as the monetary policy surprises of \citet{BauerSwanson2023} that
we use in section \ref{sec:Empirical-applications}, or $x_{t-1}$
can be enriched with additional observables (see also \citealp{HubertdeFraisseMaxtedSanganiSraer2026}).

Under these conditions, the impulse responses can be recovered by
projecting the forecast errors of $y_{t+h}$ on the proxy innovations.
However, the forecast errors in \eqref{eq:MAy} cannot be used directly,
because, in general, the optimal forecast $y^{*}_{t+h\mid t-1}$ depends
on past structural shocks, which are not observed. We therefore replace
it with the feasible forecast $y_{t+h\mid t-1}$, the linear projection
of $y_{t+h}$ on $x_{t-1}$. The corresponding forecast error is 
\begin{equation}
e^{(h)}_{t+h}=y_{t+h}-y_{t+h\mid t-1}=\sum^{h}_{s=0}\Theta_{s}\varepsilon_{t+h-s}+\big(y^{*}_{t+h\mid t-1}-y_{t+h\mid t-1}\big),\label{eq:forecast_error}
\end{equation}
where the term in parentheses is the difference between the optimal
and the feasible forecast. This term is orthogonal to $\zeta_{t}$,
because it is a linear combination of past structural shocks, which
are orthogonal to $\zeta_{t}$ by \eqref{eq:leadlag}, and of past
observables, which are orthogonal to $\zeta_{t}$ by construction.
Therefore, projecting $e^{(h)}_{t+h}$ on $\zeta_{t}$ yields 
\begin{align}
e^{(h)}_{t+h} & =\mathbb{E}\big[e^{(h)}_{t+h}\zeta_{t}'\big]V^{-1}_{\zeta}\zeta_{t}+\xi^{(h)}_{t+h}\nonumber \\
 & =\Theta_{h}\,\mathbb{E}[\varepsilon_{t}\zeta_{t}']V^{-1}_{\zeta}\zeta_{t}+\xi^{(h)}_{t+h}=\theta_{h}\pi'\zeta_{t}+\xi^{(h)}_{t+h},\label{eq:projection}
\end{align}
where $V_{\zeta}=\mathrm{var}(\zeta_{t})$ and $\xi^{(h)}_{t+h}$
is uncorrelated with $\zeta_{t}$. The second equality follows from
\eqref{eq:leadlag}, since $\zeta_{t}$ is also uncorrelated with
the shocks after time $t$. The third uses \eqref{eq:relevance} and
\eqref{eq:exogeneity}, with $\pi'=[\Theta_{0}]_{1,1}\,\alpha'V^{-1}_{\zeta}$,
which is the same at all horizons. Notice that this result holds even
if the feasible forecasts built with past values of $y_{t}$ and $z_{t}$
are not exactly the same as the optimal ones built with the knowledge
of all the past structural shocks \citep{PlagborgMollerWolf2021}.

Equation \eqref{eq:projection} has the structure of an IV model.
The equation for the first variable at horizon $h=0$ is the first
stage, with coefficients $\pi'$. The equations for all other variable-horizon
pairs are the second-stage equations in reduced form, with coefficients
$\theta_{i,h}\pi'$ proportional to those of the first stage. Thus,
the impulse responses of interest correspond to the IV coefficients.

There are two approaches to estimating these coefficients. The first
is to take \eqref{eq:projection} directly to the data, horizon by
horizon. Since $z_{t\mid t-1}$ and $y_{t+h\mid t-1}$ are linear
in $x_{t-1}$, \eqref{eq:projection} can be written as 
\begin{equation}
y_{t+h}=\theta_{h}\pi'z_{t}+\Gamma_{h}x_{t-1}+\xi^{(h)}_{t+h},\qquad h=0,1,2,\ldots,\label{eq:LPsystem}
\end{equation}
where $\Gamma_{h}x_{t-1}=y_{t+h\mid t-1}-\theta_{h}\pi'z_{t\mid t-1}$,
and $\xi^{(h)}_{t+h}$ is uncorrelated with both $z_{t}$ and $x_{t-1}$.
Equation \eqref{eq:LPsystem} is thus the linear projection of $y_{t+h}$
on $z_{t}$ and $x_{t-1}$, that is, a local projection (LP), as in
\citet{Jorda2005}. LP-IV estimates $\theta_{i,h}$ by an IV regression
of $y_{i,t+h}$ on $y_{1,t}$, using $z_{t}$ as instruments and $x_{t-1}$
as controls. Sections \ref{sec:WIRprior} and \ref{sec:Robust-LP-IV}
build on \eqref{eq:LPsystem} to develop our robust inferential approach
for LP-IV.

The second approach is to use \eqref{eq:projection} only at $h=0$,
and to obtain the responses at longer horizons from a VAR. Since $z_{t\mid t-1}$
and $y_{t\mid t-1}$ are linear in $x_{t-1}$, stacking $z_{t}=z_{t\mid t-1}+\zeta_{t}$
and \eqref{eq:projection} at $h=0$ gives the VAR 
\begin{equation}
\begin{pmatrix}z_{t}\\
y_{t}
\end{pmatrix}=\begin{pmatrix}c_{z}\\
c_{y}
\end{pmatrix}+\sum^{p}_{j=1}\begin{pmatrix}A_{z,j} & A_{y,j}\\
B_{z,j} & B_{y,j}
\end{pmatrix}\begin{pmatrix}z_{t-j}\\
y_{t-j}
\end{pmatrix}+\begin{pmatrix}I_{k} & 0\\
\theta_{0}\pi' & I_{n}
\end{pmatrix}\begin{pmatrix}\zeta_{t}\\
\xi_{t}
\end{pmatrix},\label{eq:VARsystem}
\end{equation}
where $\xi_{t}=\xi^{(0)}_{t}$ has covariance matrix $V_{\xi}$ and
is uncorrelated with $\zeta_{t}$. With $p$ sufficiently large, iterating
this VAR forward reproduces the forecast errors $e^{(h)}_{t+h}$ in
\eqref{eq:forecast_error}, and hence the coefficients $\theta_{h}\pi'$
on $\zeta_{t}$, at all horizons. Therefore, $\theta_{h}$ is the
response of $y_{t+h}$ to an impulse in $\zeta_{t}$ that raises $y_{1,t}$
by one unit on impact. Following \citet{StockWatson2018}, we refer
to this approach as SVAR-IV. In practice, the lags of $z_{t}$ are
usually omitted from the equations for $y_{t}$ \citep{MertensRavn2013,GertlerKaradi2015}.
This is a valid strategy when past values of $z_{t}$ do not help
to predict $y_{t}$, but not in general. Sections \ref{sec:WIRprior}
and \ref{sec:SVAR-IV} build on \eqref{eq:VARsystem}, allowing for
the inclusion or exclusion of these proxy lags, to develop our robust
inferential approach for SVAR-IV.

LP-IV and the VAR in \eqref{eq:VARsystem} differ in how they estimate
the responses at horizons beyond impact: LPs estimate the responses
at each horizon directly; VARs estimate the impact response and propagate
it to longer horizons using the estimated dynamics of the system,
which amounts to extrapolation at horizons longer than $p$. For a
detailed comparison of their finite-sample properties, including bias
and variance, see \citet{LiPlagborgMollerWolf2024} and \citet{MontielOleaPlagborgMollerQianWolf2026}.
What the two approaches share is the first stage and, hence, the exposure
to weak proxies, to which we turn next.

\section{A WIR prior for Bayesian inference\label{sec:WIRprior}}

When the proxies are strong, conventional estimators of the impulse
responses $\theta_{h}$, such as two-stage least squares (TSLS) in
LP-IV, are consistent and asymptotically normal. When the proxies
are weak, as is often the case in macroeconomics, these estimators
can be severely biased toward the corresponding OLS estimates, which
reflect the effects of all the shocks that move $y_{1,t}$, not only
those of $\varepsilon_{1,t}$. Conventional inference is then unreliable
\citep{NelsonStartz1990b,StaigerStock1997}. The standard remedies
are to pretest for weak proxies using the first-stage $F$-statistic,
or to use weak-instrument-robust methods, such as confidence sets
obtained by inverting the Anderson--Rubin test \citep{AndersonRubin1949,MontielOleaStockWatson2021}.

Similar difficulties arise in Bayesian inference with a flat prior
on the first-stage coefficients. GLP study this problem in the canonical
IV model, and show that such a prior is unintentionally informative
about the strength of the instruments: It favors strong instruments
when their number, $k$, is greater than two, and weak instruments
when $k=1$. Inference is instead robust to weak instruments when
the prior is flat on the concentration parameter, which measures instrument
strength. The logic of this weak-instrument-robust (WIR) prior extends
to LP-IV and SVAR-IV via the common IV structure described in section
\ref{sec:General-model}.

More precisely, let $\pi$ denote the first-stage coefficients in
\eqref{eq:LPsystem} and \eqref{eq:VARsystem}, and let $\beta$ denote
the $m\times1$ vector of IV coefficients. LP-IV estimates the response
of a single variable at a time, so that $\beta=\theta_{i,h}$ and
$m=1$. SVAR-IV estimates all impact responses jointly, so that $\beta=(\theta_{2,0},\ldots,\theta_{n,0})'$
and $m=n-1$. The GLP prior, adapted to multiple outcomes, is 
\begin{equation}
\begin{gathered}p(\beta)\propto1,\qquad p(\pi\mid V_{\xi,11},Q)\propto\left(\frac{\pi'Q\pi}{V_{\xi,11}}\right)^{(m+1-k)/2}V^{-k/2}_{\xi,11}|Q|^{1/2},\\
Q=\sum^{T}_{t=1}\zeta_{t}\zeta_{t}'.
\end{gathered}
\label{eq:WIRprior}
\end{equation}
Here, $V_{\xi,11}$ is the variance of the first-stage error $\xi_{1,t}$,
and $\mu^{2}=\pi'Q\pi/V_{\xi,11}$ is the concentration parameter.
With a single outcome ($m=1$), the prior in \eqref{eq:WIRprior}
reduces to that of GLP, which is flat in $\beta$ and $\mu^{2}$.
With multiple outcomes ($m>1$), it differs from that of GLP by the
factor $(\mu^{2})^{(m-1)/2}$, which offsets the volume effect of
the flat prior on the $m-1$ additional IV coefficients. Without this
factor, the posterior would pile up near $\mu^{2}=0$ and be improper.

With a single proxy ($k=1$), the prior in \eqref{eq:WIRprior} is
flat in the reduced-form coefficients $(1,\beta')'\pi'$, and it coincides
with the Jeffreys prior for $(\beta,\pi)$ \citep{ChaoPhillips1998,KleibergenZivot2003}.
It shifts mass away from $\pi=0$, where $\beta$ is not identified,
thereby avoiding the local non-identification problem associated with
flat priors on $(\beta,\pi)$ \citep{KleibergenVanDijk1998}. The
resulting posterior has tails similar to those of the exact finite-sample
distribution of the TSLS and limited information maximum likelihood
(LIML) estimators \citep{ChaoPhillips1998,KleibergenZivot2003}, which
coincide in this case. The conventional asymptotic normal approximation,
instead, has thin tails and is unreliable under weak instruments.

With multiple proxies, the two priors differ. The Jeffreys prior for
$\pi$ does not depend on $k$ and places excessive mass on large
values of the concentration parameter $\mu^{2}$ (see remark 2 in
GLP). In contrast, our prior is flat in the scaled vector $(1,\beta')'\sqrt{\mu^{2}}$
and uniform over the direction of $Q^{1/2}\pi$. For any $m$ and
$k$, the joint posterior of $(\beta,\pi)$ under our prior is proper,
conditional on the remaining parameters, while the marginal posterior
of each IV coefficient has Cauchy-type tails, which are particularly
relevant when the proxies are weak.

The prior depends on the unobserved proxy innovations $\zeta_{t}$
through $Q$. In the next two sections, we replace $Q$ with a feasible
counterpart and describe the implementation for LP-IV and SVAR-IV.

\section{Robust LP-IV: A Bayesian approach\label{sec:Robust-LP-IV}}

As discussed in section \ref{sec:General-model}, LP-IV estimates
the response of $y_{i,t+h}$ to $\varepsilon_{1,t}$ separately for
each $i$ and $h$, using the first equation of \eqref{eq:LPsystem}
at $h=0$ and the $i$-th equation at horizon $h$. The resulting
system is 
\begin{align}
y_{1,t} & =\pi'z_{t}+\psi'x_{t-1}+\xi_{1,t},\label{eq:LP-IV-1st}\\
y_{i,t+h} & =\theta_{i,h}\pi'z_{t}+\rho'x_{t-1}+\xi^{(h)}_{i,t+h},\label{eq:LP-IV-2nd}
\end{align}
where $\psi'$ is the first row of $\Gamma_{0}$ and $\rho'$ is the
$i$-th row of $\Gamma_{h}$, and we suppress the dependence of $\rho$
on $i$ and $h$ to simplify the notation. Equation \eqref{eq:LP-IV-1st}
is the first stage, and \eqref{eq:LP-IV-2nd} is the second stage
in reduced form.

Since there is a single outcome, we use the WIR prior in \eqref{eq:WIRprior}
with $\beta=\theta_{i,h}$ and $m=1$. The feasible counterpart of
$Q$ is $\tilde{z}'\tilde{z}$, where $\tilde{z}$ is the $T\times k$
matrix of residuals from an OLS regression of $z_{t}$ on the controls,
$x_{t-1}$. Consistent with the unrestricted nature of LPs, we place
a flat prior on $\psi$ and $\rho$. Although conceptually straightforward,
Bayesian estimation of LP-IV faces two practical challenges.

First, for $h>0$, the errors $\xi^{(h)}_{i,t+h}$ in \eqref{eq:LP-IV-2nd}
are generally serially correlated, as they depend on the innovations
between $t$ and $t+h$, which overlap across observations. Their
stochastic process could be derived from \eqref{eq:VARsystem} to
construct the likelihood. Doing so, however, would undermine the main
appeal of LPs, which is to estimate impulse responses directly, without
modeling the dynamics of the system. Second, it is desirable to make
inference robust to heteroskedasticity. This is particularly important
for proxies constructed from high-frequency variation in asset prices
around specific announcements, as in our empirical applications. These
proxies are zero in periods without announcements, and large in only
a few others. Inference thus relies heavily on a small number of observations,
in which the errors may be more volatile. We address both challenges
by developing a pseudo-posterior approach.

Our approach constructs a pseudo-likelihood from $\hat{\Pi}$, the
vector stacking the OLS coefficients from regressions of $y_{1,t}$
and $y_{i,t+h}$ on $z_{t}$, after partialling out the controls.
To motivate this approach, consider first the case of $h=0$, fixed
regressors, and homoskedastic Gaussian errors with a known covariance
matrix. After integrating out the coefficients on the controls under
a flat prior, $\hat{\Pi}$ is a sufficient statistic for $(\pi,\theta_{i,0})$.
Therefore, the likelihood function is proportional to its density,
which is Gaussian with mean $(\pi',\theta_{i,0}\pi')'$. With random
regressors, $h>0$, or heteroskedastic or non-Gaussian errors, $\hat{\Pi}$
is generally no longer sufficient, but remains approximately Gaussian
in large samples:
\begin{equation}
\hat{\Pi}\overset{a}{\sim}N\left(\begin{pmatrix}\pi\\
\theta_{i,h}\pi
\end{pmatrix},\hat{V}\right),\label{eq:LP-IV-pseudolik}
\end{equation}
where $\hat{V}$ is an estimate of the covariance matrix of $\hat{\Pi}$.
Treating $\hat{V}$ as known, we use \eqref{eq:LP-IV-pseudolik} as
a pseudo-likelihood, along the lines of the limited-information and
quasi-Bayesian approaches of \citet{Kim2002}, \citet{ChernozhukovHong2003},
and \citet{Muller2013}, and combine it with the WIR prior to obtain
a pseudo-posterior. Both challenges outlined above are addressed by
the choice of $\hat{V}$, which is in general a heteroskedasticity-
and autocorrelation-consistent (HAC) estimator. However, if the controls
include enough lags, a White estimator is typically sufficient at
all horizons. The reason is that the products of the proxy innovations
and the errors are then serially uncorrelated, even if the errors
are not \citep{StockWatson2018,MontielOleaPlagborgMoller2021}.

Importantly, the approximation in \eqref{eq:LP-IV-pseudolik} remains
valid when the proxies are weak. What becomes unreliable in this case
is the conventional normal approximation for the TSLS estimator, which
relies on linearizing this estimator as a function of $\hat{\Pi}$.
The elements of $\hat{\Pi}$, instead, are OLS coefficients, and they
are asymptotically Gaussian even if $\pi$ shrinks toward zero at
rate $T^{-1/2}$, as in the weak-instrument asymptotics of \citet{StaigerStock1997}.
For this reason, \eqref{eq:LP-IV-pseudolik} is also the basis of
frequentist weak-instrument-robust inference with heteroskedastic
and serially correlated errors \citep{ASS2019}.

The following proposition characterizes the pseudo-posterior with
a single proxy ($k=1$), the case considered in our main simulations
and empirical applications. The general case of multiple proxies is
treated in appendix \ref{sec:The-pseudo-posterior}. 
\begin{prop}
\label{prop:PseudoPost_k1}For $k=1$, under the WIR prior, the pseudo-posterior
distribution of $\theta_{i,h}$ is the distribution of the ratio of
the second to the first element of a Gaussian random vector with mean
$\hat{\Pi}$ and covariance matrix $\hat{V}$. Equivalently, its density
is given by 
\begin{equation}
p(\theta_{i,h}\mid\hat{\Pi})\propto\frac{1}{b'\hat{V}^{-1}b}\,{}_{1}F_{1}\left(1;\frac{1}{2};\frac{(b'\hat{V}^{-1}\hat{\Pi})^{2}}{2b'\hat{V}^{-1}b}\right),\label{eq:PseudoPost_k1}
\end{equation}
where $b=(1,\theta_{i,h})'$ and $_{1}F_{1}$ denotes the confluent
hypergeometric function.
\end{prop}
\begin{proof}
See appendix \ref{sec:The-pseudo-posterior}.
\end{proof}

The intuition for this result is simple. With a single proxy, the
WIR prior is flat in the reduced-form coefficients, so that their
pseudo-posterior is Gaussian with mean $\hat{\Pi}$ and covariance
matrix $\hat{V}$. The impulse response $\theta_{i,h}$ is the ratio
of the second to the first element of this vector.

The proposition also highlights the computational simplicity of our
approach. Sampling from the pseudo-posterior only requires drawing
from a bivariate Gaussian distribution and taking the ratio of the
two elements for each draw. Alternatively, one can avoid simulation
error by evaluating the density \eqref{eq:PseudoPost_k1} on a grid.
Appendix \ref{sec:The-pseudo-posterior} describes an even more efficient
method, based on a change of variables that maps $\theta_{i,h}$ into
a bounded interval, so that no truncation is needed despite the Cauchy-type
tails of the pseudo-posterior. Because of these tails, its mean and
variance do not exist. In our simulations and empirical applications,
we therefore use its median as the point estimate, and its quantiles
to construct equal-tailed credible intervals.

The Cauchy-type tails matter mainly when the proxy is weak. When it
is strong, the pseudo-posterior is approximately normal, centered
at the TSLS estimator, with variance equal to its robust delta-method
variance. Our approach then delivers the same first-order inference
as conventional TSLS, so that robustness to weak proxies comes at
little cost. Appendix \ref{sec:The-pseudo-posterior} establishes
this approximation, and extends it to multiple proxies.

\section{Robust SVAR-IV: A Bayesian approach\label{sec:SVAR-IV}}

As discussed in section \ref{sec:General-model}, SVAR-IV identifies
the impact responses $\theta_{0}$ from the proxies, and obtains the
responses at longer horizons from the dynamics of the VAR in \eqref{eq:VARsystem}.
Since the impact responses of all variables are estimated jointly,
we use the WIR prior in \eqref{eq:WIRprior} with $\beta=(\theta_{2,0},\ldots,\theta_{n,0})'$
and $m=n-1$. The proxy innovations $\zeta_{t}$ are part of the VAR,
so we replace $Q$ with $V_{\zeta}$, which is proportional to the
expected value of $Q$. Conditional on the variances, the prior is
then 
\begin{equation}
p(\beta,\pi\mid V_{\zeta},V_{\xi})\propto(\pi'V_{\zeta}\pi)^{(n-k)/2},\label{eq:WIRprior_SVAR}
\end{equation}
where we absorb the factors in \eqref{eq:WIRprior} that depend only
on $V_{\xi,11}$ and $V_{\zeta}$ into the priors on $V_{\xi}$ and
$V_{\zeta}$. The constants and the lag coefficients of the VAR may
also require a prior, which we discuss below. In most of this section,
we assume that $(\zeta_{t}',\xi_{t}')'$ is Gaussian, homoskedastic
and independent over time; at the end, we also consider the case of
heteroskedasticity.

The model in \eqref{eq:VARsystem} admits several representations,
which lend themselves to different prior specifications and posterior
computation methods. Section \ref{subsec:SVAR-special} discusses
two special cases familiar from the literature: the VAR with an internal
instrument of \citet{PlagborgMollerWolf2021} and the VARX, in which
the proxies enter the equations for $y_{t}$ as exogenous variables.
Section \ref{subsec:ME} introduces an alternative, which we call
the measurement-equation representation. In this formulation of the
model, the equations for $y_{t}$ are a standard reduced-form VAR,
while the identifying information is contained in the equations for
the proxies. Section \ref{subsec:twostep} shows how this representation
leads to a simple and convenient two-step estimation procedure, which
we recommend, and section \ref{subsec:baseline} describes our baseline
specification. Finally, section \ref{subsec:SVAR-extensions} discusses
extensions to heteroskedasticity, multiple proxies and large models.

\subsection{Two familiar special cases\label{subsec:SVAR-special}}

In two special cases of \eqref{eq:VARsystem}, WIR inference requires
only minor modifications to standard Bayesian VAR methods. Both cases,
however, have limitations that motivate the alternative representation
introduced in section \ref{subsec:ME}.

\subsubsection{Internal instruments}

With a single proxy ($k=1$), \eqref{eq:VARsystem} is an unrestricted
VAR in $(z_{t},y_{t}')'$. Let $\Omega$ be the covariance matrix
of its innovations, and $L$ its lower-triangular Cholesky factor,
with $z_{t}$ ordered first. The first column of $L$ is $(V^{1/2}_{\zeta},l')'$,
where $l=V^{1/2}_{\zeta}\pi\theta_{0}$. Therefore, $\theta_{h}$
is the response of $y_{t+h}$ to the first shock in a Cholesky ordering,
divided by the impact response of $y_{1,t}$. This is the VAR with
an internal instrument of \citet{PlagborgMollerWolf2021}. The following
proposition translates the WIR prior into this parameterization.
\begin{prop}
\label{prop:WIR_internal} Let $k=1$. The WIR prior in \eqref{eq:WIRprior_SVAR}
is equivalent to a flat prior on $l$---the elements of the first
column of $L$ below the diagonal---conditional on $V_{\zeta}$ and
$V_{\xi}$.
\end{prop}
\begin{proof}
The WIR prior is flat on $\theta_{0}\pi$, conditional on $V_{\zeta}$
and $V_{\xi}$ (section \ref{sec:WIRprior}). Therefore, it is flat
on $l=V^{1/2}_{\zeta}\pi\theta_{0}$. 
\end{proof}

This proposition implies that WIR inference with an internal instrument
requires only a flat prior on $l$, given $V_{\zeta}$ and $V_{\xi}$.
The priors on the other parameters, the posterior simulation and the
computation of the impulse responses follow the standard practice
of a Bayesian VAR. Diffuse priors of the form $p(\Omega)\propto|\Omega|^{-c}$,
including the Jeffreys prior, imply a flat prior on $l$. Thus, a
Bayesian VAR with an internal instrument and such a prior is robust
to weak proxies. The conjugate prior $\Omega\sim\mathcal{IW}(S,d)$,
commonly combined with the Minnesota prior, does not have this property.
With diagonal $S$ and $S_{zz}$ denoting its element for $z_{t}$,
it implies $\theta_{0}\pi\mid V_{\zeta},V_{\xi}\sim N(0,V_{\xi}/S_{zz})$,
which is approximately flat only when $S_{zz}$ is small relative
to $\sum_{t}\zeta^{2}_{t}$. Setting $S_{zz}=0$ makes it exactly
flat.

WIR inference with an internal instrument is therefore straightforward.
However, it has two limitations. First, it applies only to a single
proxy. With $k>1$, the coefficient matrix $\theta_{0}\pi'$ on $\zeta_{t}$
has rank one, a restriction that an unrestricted VAR in $(z_{t}',y_{t}')'$
does not impose. Second, the proxy is treated as an additional variable
in the VAR. In large models, the lag coefficients require an informative
prior, such as the Minnesota prior. However, the equation for the
proxy and the coefficients on its lags in the equations for $y_{t}$
may call for different degrees of shrinkage than the rest of the VAR.
This complicates posterior computation by breaking the usual Kronecker
structure, although some forms of asymmetric shrinkage can preserve
conjugacy, as shown by \citet{Chan2022}.

\subsubsection{VARX}

When the proxies are unpredictable ($A_{z,j}=A_{y,j}=0$ for all $j=1,...,p$),
the equations for $z_{t}$ in \eqref{eq:VARsystem} reduce to $z_{t}=c_{z}+\zeta_{t}$.
Substituting $\zeta_{t}=z_{t}-c_{z}$ into the equations for $y_{t}$
gives 
\begin{equation}
y_{t}=c+\sum^{p}_{j=1}\left(B_{z,j}z_{t-j}+B_{y,j}y_{t-j}\right)+\theta_{0}\pi'z_{t}+\xi_{t},\qquad c=c_{y}-\theta_{0}\pi'c_{z}.\label{eq:VARX}
\end{equation}
This is the expression of a VARX in which the proxies are exogenous
variables. With a single proxy, the WIR prior is flat in the coefficients
$\theta_{0}\pi$ on $z_{t}$, conditional on the variances (section
\ref{sec:WIRprior}). Since the equation for $z_{t}$ involves only
$c_{z}$ and $V_{\zeta}$, the posterior of the VARX parameters can
be computed from \eqref{eq:VARX} alone, using a flat prior on $\theta_{0}\pi$
and any prior on the remaining coefficients. Moreover, since $z_{t}=c_{z}+\zeta_{t}$,
$\theta_{h}$ is the response of $y_{t+h}$ to a change in $z_{t}$,
normalized by the impact response of $y_{1,t}$.

As with internal instruments, WIR inference is straightforward. However,
the VARX in \eqref{eq:VARX} requires the proxies to be unpredictable.
If $z_{t}$ depends on its own lags or on lags of $y_{t}$, the coefficients
on these lags in \eqref{eq:VARX} become $B_{z,j}-\theta_{0}\pi'A_{z,j}$
and $B_{y,j}-\theta_{0}\pi'A_{y,j}$, respectively. The impact response
is still estimated consistently, but its propagation is distorted:
The VARX holds future proxies fixed, whereas these respond to past
values of $z_{t}$ and $y_{t}$. Another limitation of the VARX approach
is the extension to multiple proxies. In this case, $\theta_{0}\pi'$
is an $n\times k$ matrix with reduced rank, and direct sampling is
not appropriate for posterior evaluation, which instead requires Markov
chain Monte Carlo methods.

\subsection{The measurement-equation representation\label{subsec:ME}}

This subsection introduces an alternative representation of \eqref{eq:VARsystem}
that avoids the limitations of internal instruments and the VARX.
It accommodates any number of proxies and any prior on the VAR, without
requiring the proxies to be unpredictable. The key idea is to reverse
the projection in \eqref{eq:VARsystem}: Rather than expressing the
innovations in $y_{t}$ in terms of those in $z_{t}$, we project
the innovations in $z_{t}$ onto those in $y_{t}$.

Let $u_{t}=\theta_{0}\pi'\zeta_{t}+\xi_{t}$ be the innovations in
$y_{t}$ in \eqref{eq:VARsystem}, with covariance matrix $V_{u}=V_{\xi}+\theta_{0}\pi'V_{\zeta}\pi\theta_{0}'$.
Projecting the proxy innovations onto $u_{t}$ gives 
\begin{equation}
\zeta_{t}=\Lambda u_{t}+r_{t},\qquad\Lambda=V_{\zeta}\pi\theta_{0}'V^{-1}_{u},\label{eq:reverse_projection}
\end{equation}
where $r_{t}$ is uncorrelated with $u_{t}$ and has covariance matrix
$V_{r}=V_{\zeta}-\Lambda V_{u}\Lambda'$. The $k\times n$ matrix
$\Lambda$ has rank one and can therefore be factored as $\Lambda=\delta\gamma'$,
with $\delta_{1}=1$: 
\begin{equation}
\delta=\frac{V_{\zeta}\pi}{[V_{\zeta}\pi]_{1}},\qquad\gamma=[V_{\zeta}\pi]_{1}V^{-1}_{u}\theta_{0}.
\end{equation}
Conversely, 
\begin{equation}
\theta_{0}=\frac{V_{u}\gamma}{[V_{u}\gamma]_{1}}.\label{eq:theta_gamma}
\end{equation}

Substituting \eqref{eq:reverse_projection} into \eqref{eq:VARsystem}
gives 
\begin{equation}
\begin{pmatrix}z_{t}\\
y_{t}
\end{pmatrix}=\begin{pmatrix}c_{z}\\
c_{y}
\end{pmatrix}+\sum^{p}_{j=1}\begin{pmatrix}A_{z,j} & A_{y,j}\\
B_{z,j} & B_{y,j}
\end{pmatrix}\begin{pmatrix}z_{t-j}\\
y_{t-j}
\end{pmatrix}+\begin{pmatrix}I_{k} & \delta\gamma'\\
0 & I_{n}
\end{pmatrix}\begin{pmatrix}r_{t}\\
u_{t}
\end{pmatrix}.\label{eq:MErep}
\end{equation}
In \eqref{eq:MErep}, the equations for $y_{t}$ are a standard reduced-form
VAR, with innovations $u_{t}$ and unrestricted parameters $c_{y}$,
$B_{z,j}$, $B_{y,j}$ and $V_{u}$. The identifying information is
in the equations for the proxies, through the loadings $\delta\gamma'$
of $z_{t}$ on $u_{t}$. These equations treat the proxies as noisy
measures of $\gamma'u_{t}$, which is proportional to the projection
of $\varepsilon_{1,t}$ on $u_{t}$. For this reason, we call \eqref{eq:MErep}
the measurement-equation representation. With a single proxy, $V_{u}\gamma$
is the covariance between $u_{t}$ and $z_{t}$, so that $\theta_{0}$
is proportional to this covariance, as in standard SVAR-IV \citep{MertensRavn2013,StockWatson2018}.

The following proposition translates the WIR prior into the parameters
of \eqref{eq:MErep}. Since the mapping between the two representations
involves the innovation variances, we complement the prior in \eqref{eq:WIRprior_SVAR}
with priors on $V_{\zeta}$ and $V_{\xi}$ that yield a convenient
form in the measurement-equation representation.
\begin{prop}
\label{prop:WIR_ME}Let $S$ be an $n\times n$ positive definite
matrix and $d>n-1$. The WIR prior in \eqref{eq:WIRprior_SVAR}, combined
with $V_{\xi}\sim\mathcal{IW}(S,d+2)$ and $p(V_{\zeta})\propto|V_{\zeta}|^{-(d+k+1)/2}$,
is equivalent to the following prior on $V_{u}$, $\gamma$, $\delta$
and $V_{r}$: 
\begin{enumerate}
\item $V_{u}\sim\mathcal{IW}(S,d)$, independent of $\gamma$, $\delta$
and $V_{r}$; 
\item $\gamma\mid\delta,V_{r}\sim N\big(0,\Phi S^{-1}\big)$, where $\Phi=\left(\delta'V^{-1}_{r}\delta\right)^{-1}$; 
\item $\delta\mid V_{r}$ is distributed as $x/x_{1}$, where $x\sim N(0,V_{r})$; 
\item $p(V_{r})\propto|V_{r}|^{-(d+k+2)/2}$. 
\end{enumerate}
\end{prop}
\begin{proof}
See appendix \ref{app:proof_WIR_ME}. 
\end{proof}

In the measurement-equation representation, the WIR prior takes a
simple form. The covariance matrix of the innovations in $y_{t}$,
$V_{u}$, has the conjugate inverse-Wishart prior commonly used in
Bayesian VARs. Conditional on $\delta$ and $V_{r}$, $\gamma$ has
a zero-mean Gaussian prior with precision $\Phi^{-1}S$, while the
likelihood has precision $\Phi^{-1}\sum_{t}u_{t}u_{t}'$. When $d=n+2$,
for example, $S$ is the prior mean of $V_{u}$, and the prior on
$\gamma$ carries approximately the information of one observation.
Although it is centered at zero, this is still the WIR prior: With
a single proxy, it corresponds to the flat prior on $\theta_{0}\pi$
of section \ref{subsec:SVAR-special}, expressed in terms of different
parameters.

The constants and the lag coefficients of the VAR are the same in
\eqref{eq:VARsystem} and \eqref{eq:MErep}, so their priors are unaffected
by the change of representation. For example, $(c_{y},B_{z,j},B_{y,j})$
can have a Minnesota prior, conditional on $V_{u}$.
\begin{rem}[A single proxy]
\label{rem:ME_k1}With $k=1$, $\delta=1$ and $\Phi=V_{r}$, so
that \eqref{eq:reverse_projection} is a regression of $\zeta_{t}$
on $u_{t}$, with coefficients $\gamma$ and residual variance $V_{r}$.
Proposition \ref{prop:WIR_ME} gives this regression a conjugate prior
centered at zero, $\gamma\mid V_{r}\sim N(0,V_{r}S^{-1})$, with $p(V_{r})\propto V^{-(d+3)/2}_{r}$.
Combined with $V_{u}\sim\mathcal{IW}(S,d)$, this is the inverse-Wishart
prior 
\[
\Omega\sim\mathcal{IW}\left(\begin{pmatrix}0 & 0\\
0 & S
\end{pmatrix},d+1\right)
\]
on the covariance matrix of the innovations in $(z_{t},y_{t}')'$,
which is improper because the prior scale of the proxy is zero. It
is thus the conjugate prior of the VAR with an internal instrument
in section \ref{subsec:SVAR-special}, with $S_{zz}$ set to zero,
which makes the prior on $\theta_{0}\pi$ flat given $V_{\zeta}$
and $V_{\xi}$.
\end{rem}

\subsection{Two-step estimation of the measurement-equation representation\label{subsec:twostep}}

The main advantage of the measurement-equation representation is that
the posterior can be computed in two independent steps: one for the
equations for $y_{t}$ and one for the proxy equations. Substituting
$u_{t}=y_{t}-c_{y}-\sum^{p}_{j=1}(B_{z,j}z_{t-j}+B_{y,j}y_{t-j})$
into the equations for $z_{t}$ in \eqref{eq:MErep} gives 
\begin{equation}
z_{t}=(c_{z}-\delta\gamma'c_{y})+\sum^{p}_{j=1}\big[(A_{z,j}-\delta\gamma'B_{z,j})z_{t-j}+(A_{y,j}-\delta\gamma'B_{y,j})y_{t-j}\big]+\delta\gamma'y_{t}+r_{t}.\label{eq:proxy_reg}
\end{equation}
Since $r_{t}$ is independent of $u_{t}$, the likelihood factors
into two terms: the likelihood of the equations for $y_{t}$, which
depends only on $(c_{y},B_{z,j},B_{y,j},V_{u})$, and the likelihood
of \eqref{eq:proxy_reg}, a regression of $z_{t}$ on a constant,
the lags of $z_{t}$ and $y_{t}$, and contemporaneous $y_{t}$. The
latter depends only on its regression coefficients and $V_{r}$. 

The posterior factors in the same way if the prior is flat on $c_{z}$,
$A_{z,j}$ and $A_{y,j}$, $j=1,\ldots,p$, and the prior on the remaining
parameters is the product of a prior on $(c_{y},B_{z,j},B_{y,j},V_{u})$
and a prior on $(\delta,\gamma,V_{r})$, as in proposition \ref{prop:WIR_ME}.
To see this, note that, conditional on $(c_{y},B_{z,j},B_{y,j},\delta,\gamma)$,
the coefficients on the constant and the lags in \eqref{eq:proxy_reg}
are translations of $(c_{z},A_{z,j},A_{y,j})$. The flat prior on
the latter therefore induces a flat prior on the former. As a result,
the parameters of the equations for $y_{t}$ and those of \eqref{eq:proxy_reg}
are independent a posteriori.

Each posterior draw is therefore obtained in two steps:
\begin{enumerate}
\item Draw $(c_{y},B_{z,j},B_{y,j},V_{u})$ from the posterior of the equations
for $y_{t}$, with $V_{u}\sim\mathcal{IW}(S,d)$ and any prior on
the constants and lag coefficients conditional on $V_{u}$, such as
the Minnesota prior. 
\item Independently, draw the parameters of \eqref{eq:proxy_reg} from the
posterior of this regression, with the prior of proposition \ref{prop:WIR_ME}
on $(\delta,\gamma,V_{r})$ and a flat prior on the coefficients on
the constant and the lags. 
\end{enumerate}
Each pair of draws gives the impact responses $\theta_{0}=V_{u}\gamma/[V_{u}\gamma]_{1}$,
as in \eqref{eq:theta_gamma}. The responses at longer horizons are
obtained by iterating the joint VAR forward, as in section \ref{sec:General-model}.

With $k=1$, the prior of remark \ref{rem:ME_k1} is conjugate, and
step 2 is a standard Bayesian linear regression. If the prior in step
1 is also conjugate, as with the conjugate Minnesota prior, both steps
can be sampled directly, without Markov chain Monte Carlo. With $k>1$,
step 2 becomes a reduced-rank regression, which can also be sampled
directly, as discussed in section \ref{subsec:SVAR-extensions}.

This procedure overcomes the limitations of the approaches in section
\ref{subsec:SVAR-special}. Unlike internal instruments, it accommodates
multiple proxies and allows any prior on the $y_{t}$ equations. Unlike
the VARX, it does not require the proxies to be unpredictable. The
separation between the two steps also facilitates inference under
heteroskedasticity in the proxy equations, as in our empirical applications.

\subsection{Baseline specification of our SVAR-IV\label{subsec:baseline}}

In our baseline specification, we omit the lags of $z_{t}$ from the
equations for $y_{t}$ (setting $B_{z,j}=0$), as is common in SVAR-IV.
This is a good approximation when they add little to the prediction
of $y_{t}$, beyond what the lags of $y_{t}$ already capture.\footnote{If the lags of $z_{t}$ help to predict $y_{t}$, they must be retained
in the equations for $y_{t}$. The two steps of section \ref{subsec:twostep}
remain independent, but the responses at longer horizons also depend
on the dynamics of the proxies. With $k=1$, the resulting model is
the VAR with an internal instrument of section \ref{subsec:SVAR-special},
estimated with separate priors for the VAR and the proxy equation.} Step 1 then reduces to a standard Bayesian VAR in $y_{t}$, which
can be iterated forward from $\theta_{0}$ to obtain the responses
at longer horizons. Moreover, the coefficients on the lags of $z_{t}$
in \eqref{eq:proxy_reg} reduce to $A_{z,j}$, so they can have any
prior independent of the parameters of step 1, and the number of these
lags can differ from $p$. The flat prior is still needed on $c_{z}$
and $A_{y,j}$, $j=1,\ldots,p$.

Setting $B_{z,j}=0$ has a further advantage. The variables in $y_{t}$
are often available over a longer period than the proxies. Since the
equations for $y_{t}$ do not involve the proxies, step 1 can use
the longer sample without affecting the posterior factorization, provided
that the VAR parameters are stable across the two samples.

The remaining specification choices for the baseline SVAR-IV used
in our simulations are as follows. Consistent with the data-generating
process, we assume homoskedastic and Gaussian errors. In the equations
for $y_{t}$ (step 1), we use a flat prior on the constant and a standard
conjugate Minnesota prior on the lag coefficients, with a random-walk
prior mean. To facilitate comparisons with other methods, we fix the
overall tightness parameter at $\lambda=100$, implying negligible
shrinkage. The residual covariance matrix has the prior $V_{u}\sim\mathcal{IW}(S,d)$
of proposition \ref{prop:WIR_ME}, where $d=n+2$ and $S$ is diagonal,
with the residual variances from univariate AR(1) regressions on the
diagonal. In the equations for $z_{t}$ (step 2), we include no lags
of $z_{t}$, since the simulated proxies are serially uncorrelated
by construction. We use a flat prior on the constant and the coefficients
on the lags of $y_{t}$, and the prior of proposition \ref{prop:WIR_ME}
on $(\delta,\gamma,V_{r})$, which is conjugate with a single proxy
(remark \ref{rem:ME_k1}).

In the empirical applications, we depart from this baseline in three
ways. First, in step 1, rather than fixing $\lambda$ at $100$, we
draw it from its marginal posterior, using the Gamma hyperprior of
\citet{GLP2015}, with mode 0.2 and standard deviation 0.4. Second,
in step 2, we include two lags of $z_{t}$, with a flat prior on their
coefficients, to allow for serial correlation in the proxies. Third,
also in step 2, we use the heteroskedasticity-robust pseudo-likelihood
and the corresponding prior described in section \ref{subsec:SVAR-extensions}.
In both the simulations and the applications, the posterior can be
sampled directly. As for LP-IV, we use the posterior median of the
responses as the point estimate, and posterior quantiles to construct
equal-tailed credible intervals.
\begin{rem}[Relation to the standard SVAR-IV estimator]
\label{rem:GK}With $k=1$, $B_{z,j}=0$, no lags of $z_{t}$ in
\eqref{eq:proxy_reg} and the same sample in both steps, the least-squares
counterpart of our two-step procedure is the standard SVAR-IV estimator
\citep{MertensRavn2013,GertlerKaradi2015}. This is because $\hat{V}_{u}\hat{\gamma}$
is then the sample covariance between the VAR residuals and the proxy.
With a strong proxy and a diffuse prior on the VAR coefficients, the
two approaches deliver approximately the same inference in large samples.
A Bayesian version of the standard estimator that regresses $z_{t}$
on the VAR residuals, draw by draw, is not equivalent to our procedure.
It imposes $A_{y,j}=0$, so that the coefficients on the lags of $y_{t}$
in \eqref{eq:proxy_reg} become $-\gamma'B_{y,j}$. The proxy equation
then carries information about the VAR coefficients, which this approach
ignores. When the proxies are predictable, this can distort the posterior
of the impact responses. 
\end{rem}

\subsection{Extensions\label{subsec:SVAR-extensions}}

This subsection extends the baseline procedure to heteroskedasticity,
multiple proxies and large models. We use the first extension in our
empirical applications.

\subsubsection{Heteroskedasticity}

As discussed in section \ref{sec:Robust-LP-IV}, it is desirable to
make inference robust to heteroskedasticity, particularly when the
proxies are constructed from high-frequency data. In our baseline
specification, the proxies enter only step 2, which can be made robust
by replacing its likelihood with a pseudo-likelihood, as for LP-IV.
With $k=1$, let $\hat{\gamma}$ be the OLS estimate of the coefficients
on $y_{t}$ in \eqref{eq:proxy_reg}, and $\hat{V}_{\gamma}$ a heteroskedasticity-robust
estimate of its covariance matrix (with a degrees-of-freedom correction).
The pseudo-likelihood $\hat{\gamma}\sim N(\gamma,\hat{V}_{\gamma})$
and a flat prior on $\gamma$ give the pseudo-posterior $\gamma\mid\hat{\gamma}\sim N(\hat{\gamma},\hat{V}_{\gamma})$.
We use a flat prior, rather than the Gaussian prior of remark \ref{rem:ME_k1},
because the variance of the latter is proportional to $V_{r}$, which
does not appear in the pseudo-likelihood. Moreover, conditional on
$V_{u}$, a flat prior on $\gamma$ is flat on $V_{u}\gamma=V_{\zeta}\pi\theta_{0}$,
like the WIR prior with a single proxy. The choice has little effect
in practice, since the Gaussian prior carries the information of about
one observation. Given $V_{u}$, the impact responses $\theta_{i,0}=[V_{u}\gamma]_{i}/[V_{u}\gamma]_{1}$
are then distributed as ratios of two elements of a Gaussian vector
with mean $V_{u}\hat{\gamma}$ and covariance matrix $V_{u}\hat{V}_{\gamma}V_{u}$,
as for LP-IV in proposition \ref{prop:PseudoPost_k1}.

Step 1 is unchanged, so that heteroskedasticity is taken into account
in the proxy equation, but not in the VAR, which determines $V_{u}$
and the propagation of the shock. In a variant (labeled ``White YZ''),
we also replace the likelihood of the VAR with a pseudo-likelihood,
based on the OLS estimates of its coefficients and their heteroskedasticity-robust
covariance matrix, combined with the Minnesota prior, and draw $V_{u}$
given the coefficients as in the homoskedastic case. This variant
should be used with care when the number of VAR coefficients is large
relative to the sample size: The robust covariance matrix is then
imprecise, and its inverse, which the posterior combines with the
prior, is biased upward. 

\subsubsection{Multiple proxies}

With $k>1$, the coefficient matrix $\delta\gamma'$ on $y_{t}$ in
\eqref{eq:proxy_reg} has rank one, and the second step is a reduced-rank
regression. Under the prior of proposition \ref{prop:WIR_ME}, its
posterior can still be sampled directly, without Markov chain Monte
Carlo methods. The marginal posterior of $\delta$ has a closed form
and can be drawn by rejection sampling.\footnote{Let $\hat{z}_{t}$ and $\hat{y}_{t}$ be the residuals from regressing
$z_{t}$ and $y_{t}$ on the constant and the lags in \eqref{eq:proxy_reg},
and define $M=\sum_{t}\hat{z}_{t}\hat{z}_{t}'$ and $M_{S}=M-\sum_{t}\hat{z}_{t}\hat{y}_{t}'\big(S+\sum_{t}\hat{y}_{t}\hat{y}_{t}'\big)^{-1}\sum_{t}\hat{y}_{t}\hat{z}_{t}'$.
The posterior density of $\delta$ is proportional to $(\delta'M^{-1}_{S}\delta)^{(\nu-k)/2}(\delta'M^{-1}\delta)^{-\nu/2}$,
where $\nu=T+d+1-K$, $T$ is the number of observations, and $K$
is the number of coefficients on the constant and the lags in each
proxy equation. This function is homogeneous of degree $-k$ in $\delta$,
and therefore defines a distribution over the direction of $\delta$,
from which we draw by rejection sampling.} Conditional on $\delta$, $(\gamma,V_{r})$ can be drawn from normal
and inverse-Wishart distributions. The VARX in \eqref{eq:VARX}, whose
coefficient matrix $\theta_{0}\pi'$ on $z_{t}$ also has rank one,
can be estimated with $k>1$ by Markov chain Monte Carlo methods.

\subsubsection{Large models}

Each equation in \eqref{eq:proxy_reg} has $np$ coefficients on the
lags of $y_{t}$, with a flat prior, which may be too many when $n$
is large. In this case, one can instead place a Minnesota prior on
the coefficients $A_{y,j}$ in the proxy equations. These equations
are then no longer independent of the first step. We therefore use
the representation in \eqref{eq:MErep}, with $u_{t}$ computed from
each posterior draw of the VAR. This yields a cut posterior \citep{Plummer2015},
which ignores the information that the proxies carry about the VAR
parameters. As the prior on $A_{y,j}$ becomes diffuse, the cut posterior
approaches the exact two-step posterior; as it concentrates at zero,
the procedure approaches the cut posterior that imposes $A_{y,j}=0$,
as in remark \ref{rem:GK}. With $k=1$, posterior draws can still
be obtained directly, with the tightness of the prior on $A_{y,j}$
drawn from its conditional posterior. 

\section{Simulation evidence with a realistic data-generating process\label{sec:Simulation-evidence}}

In this section, we compare the repeated-sample properties of the
robust Bayesian methods developed in this paper with those of alternative
frequentist procedures. Although Bayesian inference conditions on
the observed data and is not designed to achieve repeated-sample guarantees,
evaluating its frequentist properties is nevertheless informative.
To conduct this comparison in a realistic setting, we simulate data
from the micro-founded DSGE model of \citet{GiannonePrimiceri2026},
which captures several key features of U.S. macroeconomic dynamics.

The model features a fairly standard New Keynesian structure. Households
maximize utility over consumption and leisure, with habit formation
in consumption; firms maximize profits subject to Calvo-style nominal
rigidities; and the monetary authority sets the nominal interest rate
according to a Taylor-type rule with interest rate inertia. The economy
is driven by several disturbances: a cost-push shock, which affects
the elasticity of substitution among intermediate goods; a demand
shock, which reflects shifts in intertemporal preferences; a technology
shock; and three types of monetary policy shocks---innovations to
the inflation target, contemporaneous policy surprises, and anticipated
policy disturbances. These anticipated disturbances capture policymakers' forward guidance
and help the model account for the extended period during which U.S.
policy rates remained at the zero lower bound. The model is estimated
over the period 1997Q1--2019Q4 using the growth rates of GDP and
the GDP deflator, as well as the federal funds rate and the one-year
interest rate.

While our empirical applications in section \ref{sec:Empirical-applications}
consider two types of shocks, in our simulation design we focus on
the identification of contemporaneous monetary policy shocks using
a single proxy (results with multiple proxies are reported in appendix
\ref{sec:Additional-simulation-results}). We consider LP-IV and SVAR-IV
models estimated with simulated data on log GDP, inflation and the
one-year interest rate. We compare the performance of several alternative
inferential procedures across a wide range of instrument strengths
by varying the amount of measurement error in the proxy. Specifically,
we proceed as follows:
\begin{enumerate}
\item We fix the model parameters at their posterior mode and construct
the proxy as 
\[
z_{t}=\sqrt{R^{2}}\varepsilon^{mp}_{t}+\sqrt{1-R^{2}}v_{t},
\]
where $\varepsilon^{mp}_{t}$ is the standardized monetary policy
shock and $v_{t}\sim\mathcal{N}(0,1)$ is i.i.d. measurement error,
independent of the model's structural disturbances. By construction,
$R^{2}$ is the fraction of the variance of the monetary policy shock
explained by the proxy (or vice versa), with $R^{2}=1$ corresponding
to perfect measurement.
\item We consider a grid of nine values of $R^{2}$ ranging from zero to
one, chosen to span a wide range of expected first-stage $F$-statistics.
The first-stage regression includes the one-year interest rate as
the dependent variable, and the proxy, a constant, and four lags of
the three observables as regressors. The expected first-stage $F$-statistic
is 
\[
E(F)\simeq1+\mu^{2}\simeq1+(T-K)\frac{R^{2}s}{1-R^{2}s},
\]
where $\mu^{2}$ is the concentration parameter, $T-K=183$ is the
number of observations in the first-stage regression minus the number
of controls, and $s\simeq0.134$ is the share of the variance of the
one-year rate, net of the controls, attributable to the monetary policy
shock at the DSGE posterior mode.\footnote{With a single proxy, $F=(T-K-1)\hat{\rho}^{2}/(1-\hat{\rho}^{2})$,
where $\hat{\rho}^{2}$ is the sample partial $R^{2}$ of the proxy.
Its population counterpart is $\mu^{2}\simeq(T-K)\rho^{2}/(1-\rho^{2})$,
with $E(F)\simeq1+\mu^{2}$ \citep{StockWrightYogo2002}. Since the
proxy is uncorrelated with the controls and is related to the one-year
rate only through the monetary policy shock, $\rho^{2}=R^{2}s$.} We choose $R^{2}=0$, 0.04, 0.08, 0.12, 0.16, 0.26, 0.35, 0.53, and
1, corresponding to expected $F$-statistics of approximately 1, 2,
3, 4, 5, 7.5, 10, 15, and 29.4.
\item For each value of $R^{2}$, we generate 5,000 simulated samples, each
containing 200 observations (after burn-in) on log GDP, the GDP deflator
inflation, the one-year interest rate, and the proxy. 
\end{enumerate}
Table \ref{tab:simulation-methods} summarizes the methods compared
in our simulation study. For local projections, we consider three
IV procedures, all using the one-year interest rate as the dependent
variable in the first-stage regression: conventional inference based
on two-stage least squares, denoted LP-IV (TSLS); confidence sets
obtained by inverting the \citet{AndersonRubin1949} test, denoted
LP-IV (AR); and our weak-instrument-robust Bayesian procedure, denoted
LP-IV (WIRB). For comparison, we also consider standard LPs, which
directly regress the observables on the proxy and the controls by
OLS. For VARs, we consider the proxy-VAR approach of \citet{MertensRavn2013},
with inference based on the moving block bootstrap of \citet{JentschLunsford2019},
denoted SVAR-IV (MBB); the weak-instrument-robust procedure of \citet{MontielOleaStockWatson2021},
denoted SVAR-IV (AR); and our robust Bayesian procedure, denoted SVAR-IV
(WIRB). All specifications include a constant and four lags of the
observables. In line with the data-generating process, we conduct
inference under the assumption of homoskedastic errors whenever possible.
The only exception is SVAR-IV (MBB), for which no homoskedastic version
is available; we implement this procedure with a block size of one.
The LP methods and SVAR-IV (AR) include a degrees-of-freedom correction,
as discussed in appendix \ref{sec:The-pseudo-posterior}.

\begin{table}[htbp]
\centering
\setlength{\belowcaptionskip}{4pt}

\caption{Methods compared in the simulation study\label{tab:simulation-methods}}

\small
\renewcommand{\arraystretch}{1.2}
\begin{tabularx}{\textwidth}{@{}>{\raggedright\arraybackslash}p{0.2\textwidth}%
>{\raggedright\arraybackslash}X>{\raggedright\arraybackslash}X@{}}
\toprule
 & \textbf{Local projections} & \textbf{Structural VARs}\\
\midrule
OLS on the proxy & \textbf{LP}\newline OLS, conventional OLS intervals & ---\\
\addlinespace
Conventional IV & \textbf{LP-IV (TSLS)}\newline Two-stage least squares,
conventional TSLS intervals & \textbf{SVAR-IV (MBB)}\newline Mertens--Ravn
estimator, intervals based on the moving block bootstrap of \citet{JentschLunsford2019}\\
\addlinespace
Robust, frequentist & \textbf{LP-IV (AR)}\newline Anderson--Rubin test
inversion & \textbf{SVAR-IV (AR)}\newline Anderson--Rubin test inversion
\citep{MontielOleaStockWatson2021}\\
\addlinespace
Robust, Bayesian (this paper) & \textbf{LP-IV (WIRB)}\newline Pseudo-posterior 
under the WIR prior & \textbf{SVAR-IV (WIRB)}\newline Posterior under the WIR prior, using the measurement-equation representation of section \ref{subsec:ME}\\
\bottomrule
\end{tabularx}

\smallskip
\begin{minipage}{\textwidth}
\footnotesize\textit{Notes:} All specifications include a constant and
four lags of the three observables. Responses are to a shock that raises the
one-year rate by one unit on impact; LP divides the OLS coefficients by
the estimated impact on the one-year rate. Inference assumes
homoskedastic errors, except for SVAR-IV (MBB), for which the block length is set to 1. The AR procedures
deliver confidence sets by test inversion and no point estimates.
\end{minipage}
\end{table}

\begin{figure}
\centerline{\includegraphics[scale=1.75]{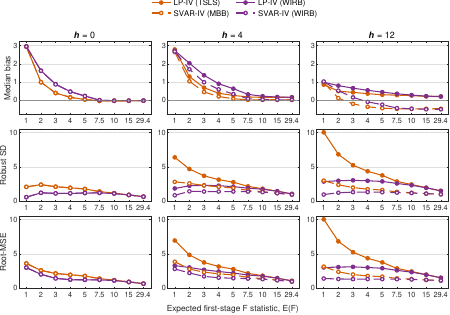}}

\caption{Median bias (top row), robust standard deviation (middle row), and
robust root mean squared error (RMSE, bottom row) of the estimated
impulse responses of GDP at horizons of $0$, $4$, and $12$ quarters.
On impact, the LP-IV (TSLS) and SVAR-IV (MBB) estimates coincide.\label{fig:Bias_SD_RMSE}}
\end{figure}

Figure \ref{fig:Bias_SD_RMSE} evaluates the accuracy of the point
estimates of the GDP impulse responses; results for inflation and
the interest rate are reported in appendix \ref{sec:Additional-simulation-results}.
The three columns correspond to horizons of zero, four, and twelve
quarters. Because the TSLS and conventional proxy-VAR estimators do
not have finite first or second moments in the case of a single proxy,
we rely on quantile-based measures of accuracy. Specifically, the
rows of the figure report, respectively, the median bias, defined
as the median of the estimation errors; the robust standard deviation,
defined as the interquartile range of the estimates divided by 1.349
(the interquartile range of the standard normal distribution); and
a robust measure of the root mean squared error (RMSE), computed as
the square root of the sum of the squared median bias and the squared
robust standard deviation. All three statistics are computed across
simulations. In each panel, the horizontal axis reports the expected
first-stage $F$-statistic associated with each of the nine values
of $R^{2}$, with higher values indicating stronger instruments. On
impact, the LP-IV (TSLS) and SVAR-IV (MBB) estimates coincide, so
their lines overlap in the first column. We omit the standard LP procedure
because its point estimates coincide with those of LP-IV (TSLS), and
the AR procedures because test inversion yields confidence sets rather
than point estimates.

The results in figure \ref{fig:Bias_SD_RMSE} are consistent with
the familiar bias--variance trade-off between local projections and
VARs documented by \citet{LiPlagborgMollerWolf2024}. The top row
reports median bias. With strong instruments, local projections are
less biased than VARs at twelve quarters, a horizon beyond the VAR's
lag length ($p=4$). Biases are instead broadly similar on impact
and at the four-quarter horizon. The middle row reports dispersion,
which is lower for VARs at four and twelve quarters. The bottom row
reports RMSE, which combines bias and variance. At these horizons,
the lower dispersion of VAR estimates more than offsets their bias,
resulting in lower RMSE.

Instrument strength adds a further dimension to this comparison. As
instruments weaken---moving toward the origin of the horizontal axis---the
median biases of all methods converge toward a common value, while
their dispersion increases at markedly different rates. At four and
twelve quarters, the robust standard deviation of the TSLS estimator
increases by a factor of roughly six, compared with about three for
the conventional proxy-VAR estimator and at most about two for the
robust Bayesian estimators. Consequently, the RMSE gap between robust
and conventional methods widens. The robust Bayesian SVAR-IV estimator
achieves the lowest RMSE at all horizons and instrument strengths,
except when instruments are strong, when it becomes comparable to
SVAR-IV (MBB).

\begin{figure}
\centerline{\includegraphics[scale=1.75]{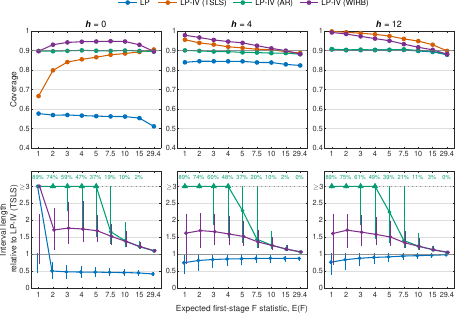}}

\caption{Coverage rates (top row) and lengths of confidence and credible intervals
(bottom row) for the impulse responses of GDP at horizons of $0$,
$4$, and $12$ quarters, using different LP-IV methods. In the bottom
panels, the vertical lines represent the interquartile range of interval
lengths, and the percentages indicate the share of simulations with
unbounded AR confidence sets.\label{fig:CoverageLengthLP}}
\end{figure}

\begin{figure}
\centerline{\includegraphics[scale=1.75]{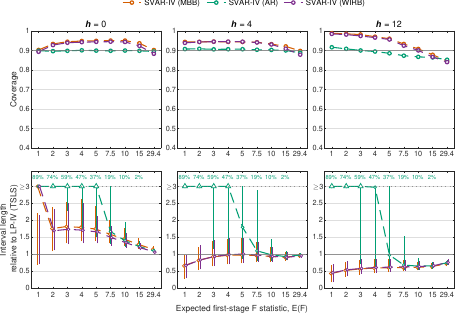}}

\caption{Coverage rates (top row) and lengths of confidence and credible intervals
(bottom row) for the impulse responses of GDP at horizons of $0$,
$4$, and $12$ quarters, using different SVAR-IV methods. In the
bottom panels, the vertical lines represent the interquartile range
of interval lengths, and the percentages indicate the share of simulations
with unbounded AR confidence sets.\label{fig:CoverageLengthVAR}}
\end{figure}

As discussed earlier, weak instruments invalidate the standard asymptotic
approximations underlying TSLS inference and can lead to misleading
assessments of uncertainty. Therefore, we now evaluate the inferential
performance of the methods in table \ref{tab:simulation-methods}
by examining the coverage and length of their intervals, as a function
of the expected $F$-statistic. Figures \ref{fig:CoverageLengthLP}
and \ref{fig:CoverageLengthVAR} report the results for LPs and VARs,
respectively. As in figure \ref{fig:Bias_SD_RMSE}, the columns correspond
to horizons of zero, four, and twelve quarters. The top row shows
the coverage of the nominal 90 percent sets. The bottom row reports
the ratio of each method's interval length to that of LP-IV (TSLS),
so values above one indicate wider intervals than those produced by
LP-IV (TSLS). The numbers in the bottom panels indicate the percentage
of simulations in which the AR confidence set is unbounded.

Figure \ref{fig:CoverageLengthLP} shows that LP estimated with OLS
produces the shortest intervals but severely undercovers, especially
on impact. This is expected, because it ignores uncertainty in the
first-stage regression. LP-IV (TSLS) generally achieves coverage close
to the nominal level with strong instruments. With weak instruments,
however, it tends to undercover on impact and overcover at four and
twelve quarters. The robust methods essentially never undercover.
LP-IV (AR) achieves the nominal coverage, but its intervals become
very long as instruments weaken. They are unbounded in about 90 percent
of simulations when $E\left(F\right)=1$, nearly 50 percent when $E\left(F\right)=4$,
and 10 percent when $E\left(F\right)=10$. This behavior reflects the result
of \citet{Dufour1997} that confidence sets with correct coverage
for any instrument strength must be unbounded with positive probability.
LP-IV (WIRB) produces shorter intervals than AR, at the cost of more
conservative coverage.

This might seem a contradiction, as one would expect a procedure that
rejects less often to produce longer intervals. To understand why
this is possible, consider the result of \citet{Dufour1997}. When
identification is arbitrarily weak, even arbitrarily large values
of the parameter of interest are plausible. To guarantee correct coverage
for every value of the parameter, AR must therefore produce unbounded
confidence sets with positive probability. The quantiles of our proper
posterior can be very far apart, but they are always finite. This
means that WIRB credible intervals cannot guarantee coverage when
the true parameters are extremely large and identification is sufficiently
weak. However, for more plausible values of the parameters, WIRB can
reject less often than AR while producing shorter intervals, as in
our simulations.

The undercoverage of LP-IV (TSLS) warrants a final remark. It is substantial
only on impact and with very weak instruments. This finding is consistent
with \citet{AngristKolesar2024}, who show that, with a single instrument,
TSLS inference is seriously distorted only when endogeneity is very
strong. In our artificial economy, endogeneity is strong for output
on impact but weaker at four and twelve quarters. Results reported
in the appendix show no undercoverage of LP-IV (TSLS) for inflation,
even on impact, or for the interest rate.

Figure \ref{fig:CoverageLengthVAR} shows the results for proxy-VAR
methods. The comparison between robust procedures mirrors that for
LP-IV: With weak instruments, SVAR-IV (WIRB) exhibits slightly more
conservative coverage than SVAR-IV (AR), but produces substantially
shorter intervals. Three additional findings stand out. First, SVAR-IV
(WIRB) intervals are shorter than those of LP-IV (WIRB) at four and
twelve quarters. Second, VAR-based inference tends to undercover with
strong instruments at twelve quarters, a horizon beyond the VAR's
lag length \citep{MontielOleaPlagborgMollerQianWolf2026ECTA}. Third,
the non-robust SVAR-IV (MBB) procedure does not undercover with weak
instruments in our just-identified setting, and produces similar results
to SVAR-IV (WIRB). This finding does not extend to settings with more
instruments: Appendix \ref{sec:Additional-simulation-results} shows
that SVAR-IV (MBB) exhibits severe undercoverage when we increase
the number of proxies.

\section{Empirical applications\label{sec:Empirical-applications}}

This section applies robust Bayesian inference to two empirical settings
that differ in instrument strength. We first revisit the oil supply
news shocks of \citet{Kanzig2021}. Whether this instrument is strong
enough for conventional inference depends on the benchmark. SVAR-IV
(WIRB) makes it unnecessary to settle this question: It guards against
weak-instrument distortions while yielding intervals close to those
obtained with conventional inference in this application. We then
examine the monetary policy shocks of \citet{BauerSwanson2023}, for
which the instrument is considerably weaker but still informative.
In this setting, the power cost of uniform size control in Anderson--Rubin
tests is substantial. Within the same SVAR specification, WIRB yields
considerably narrower intervals than Anderson--Rubin inference, even
with a flat prior on the VAR coefficients.

\subsection{The oil supply news shocks of \citet{Kanzig2021}}

\citet{Kanzig2021} studies the macroeconomic effects of shocks to
expectations about future oil supply. He constructs a proxy for oil
supply news shocks from changes in WTI futures prices around OPEC
announcements. For each contract, he measures the announcement surprise
as the change in its log price from the last trading day before the
announcement to the announcement day. He then takes the first principal
component of these surprises across contracts with maturities ranging
from one month to one year. To construct the monthly proxy, he sums
the resulting daily values within each month and assigns zero to months
without OPEC announcements. The series has since become a widely used
instrument in empirical work.

To trace the propagation of these shocks, \citet{Kanzig2021} uses
SVAR-IV and conducts inference with a moving block bootstrap (MBB).
The VAR includes the real price of oil (the WTI price deflated by
the U.S. CPI), world oil production, world oil inventories, world
industrial production, U.S. industrial production, and the U.S. CPI,
all in log levels. He estimates the VAR with 12 lags using monthly
data from 1974M1 through 2017M12. Because oil futures data are available
only from 1983M4 onward, he sets the proxy to zero before that date.
We apply SVAR-IV (WIRB) to the same specification and compare the
resulting impulse responses and intervals across methods.\footnote{We use the data in the replication files of \citet{Kanzig2021}. The
real price of oil is the WTI spot price deflated by the U.S. CPI.
World oil production is from the U.S. Energy Information Administration.
World oil inventories are a proxy constructed from OECD petroleum
stocks and U.S. crude oil and petroleum stocks, as proposed by \citet{KilianMurphy2014},
and seasonally adjusted. World industrial production is the index
of \citet{BaumeisterHamilton2019} for the OECD and six major emerging
economies. U.S. industrial production and the CPI are from FRED.}

Table \ref{tab:first_stage_F} reports first-stage $F$-statistics
from a regression of the real price of oil on the oil supply news
proxy, a constant, and 12 lags of all the variables in the VAR. The
homoskedastic $F$-statistic of 21.9 exceeds both the \citet{StaigerStock1997}
rule of thumb of 10 and the \citet{StockYogo2005} critical value
of 16.4. The heteroskedasticity-robust $F$-statistic of 10.3 falls
below the \citet{MontielOleaPflueger2013} critical value of 23.1
for a 10 percent maximal relative Nagar bias. Both statistics also
fall below the \citet{LewisMertens2026} critical values for a 10
percent maximal relative bias in the mode of the asymptotic distribution.
These critical values equal 32.1 for a single impulse response coefficient,
and rise to 74.2 for the SVAR-IV responses considered jointly over
horizons from zero to three years. Over the same horizons, the LP-IV
critical values are 368.2 for the responses of one variable and 1940.4
for all variables jointly. Moreover, applying a bootstrap diagnostic
test to the same specification, \citet{CavaliereFanelliGeorgiev2025}
strongly reject the null hypothesis that standard asymptotic inference
is valid and interpret this as evidence of a weak proxy. The oil supply
news proxy therefore passes some conventional first-stage benchmarks
but falls short of the more demanding thresholds for impulse response
inference.

\begin{table}[htbp]
\centering \caption{First-stage strength of the proxies}
\label{tab:first_stage_F} %
\begin{tabularx}{1\linewidth}{>{\raggedright\arraybackslash}Xlrr}
\toprule 
 &  & Oil supply news & Monetary policy\\
\midrule 
\multicolumn{4}{l}{\textit{First-stage $F$-statistic}}\\
Homoskedastic &  & 21.9 & 6.4\\
Heteroskedasticity-robust &  & 10.3 & 4.0\\
\midrule 
\textit{Critical values (5\% level)} & \textit{F} &  & \\
Rule of thumb \citep{StaigerStock1997} & homo. & 10 & 10\\
\citet{StockYogo2005}, 10\% maximal size & homo. & 16.4 & 16.4\\
\citet{MontielOleaPflueger2013}, 10\% maximal relative bias (Nagar) & robust & 23.1 & 23.1\\
\citet{LewisMertens2026}, 10\% maximal relative bias (mode), responses
of: & both &  & \\
\quad{}one variable, one horizon &  & 32.1 & 32.1\\
\quad{}SVAR-IV, one variable, 0--3 years &  & 74.2 & 53.8\\
\quad{}SVAR-IV, all variables, 0--3 years &  & 74.2 & 53.8\\
\quad{}LP-IV, one variable, 0--3 years &  & 368.2 & 368.2\\
\quad{}LP-IV, all variables, 0--3 years &  & 1940.4 & 1315.4\\
\bottomrule
\end{tabularx}

\vspace{4pt}
\noindent\begin{minipage}[c]{1\linewidth}%
\footnotesize\textit{Notes:} $F$-statistics are from a regression
of the real price of oil (oil supply news) or the one-year Treasury
yield (monetary policy) on the proxy, a constant and 12 lags of all
the variables. The robust $F$-statistic uses White standard errors
with a degrees-of-freedom correction. Relative bias: the bias as a
fraction of the bias with an irrelevant instrument and perfect endogeneity.
For the robust $F$-statistic, the \citet{LewisMertens2026} critical
values apply under their Option 1, which maintains the \citet{MontielOleaPflueger2013}
bias criterion.%
\end{minipage}
\end{table}

\begin{figure}
\centerline{\includegraphics[scale=1.75]{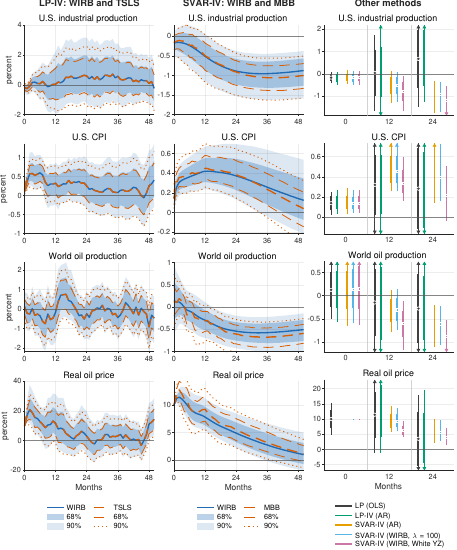}}

\caption{Impulse responses to an oil supply news shock that raises the real
price of oil by 10 percent on impact, identified using the proxy of
\citet{Kanzig2021}. All methods are heteroskedasticity-robust, except
for the VAR block of SVAR-IV (WIRB), which is robust only in the “White
YZ” specification. MBB intervals are recentered bootstrap percentiles,
as in \citet{Kanzig2021}. Dark/light shading, dashed/dotted lines,
and thick/thin intervals indicate 68/90 percent coverage. Triangles
in the right panels indicate intervals extending beyond the axis limits.\label{fig:Kaenzig}}
\end{figure}

Figure \ref{fig:Kaenzig} plots the impulse responses to an oil supply
news shock. To save space, we report responses for four of the six
VAR variables. We normalize the shock to raise the real price of oil
by 10 percent on impact, as in \citet{Kanzig2021}. The left column
compares LP-IV (WIRB) with LP-IV (TSLS), and the middle column compares
SVAR-IV (WIRB) with SVAR-IV (MBB). The MBB curves in the middle column
reproduce the results of \citet{Kanzig2021}. The right column compares
five additional methods at horizons $h=0,12,24$: LP, LP-IV (AR),
SVAR-IV (AR), SVAR-IV (WIRB) with a flat Minnesota prior ($\lambda=100$),
and SVAR-IV (WIRB) with heteroskedasticity-robust inference in both
the proxy and VAR equations (``White YZ''). All methods use heteroskedasticity-robust
inference, with two exceptions. The SVAR-IV (WIRB) and its $\lambda=100$
variant use heteroskedasticity-robust inference only in the proxy
equation. The columns use different vertical scales so that the much
wider LP-IV intervals do not obscure differences among the SVAR-IV
results.

The middle column of figure \ref{fig:Kaenzig} shows that the SVAR-IV
(WIRB) impulse responses and credible bands are very similar to the
original SVAR-IV (MBB) estimates and confidence bands. At the horizons
shown in the right column, the SVAR-IV (AR) confidence sets are also
similar to the WIRB intervals. The WIRB results change little when
we use a flat Minnesota prior on the VAR coefficients ($\lambda=100$)
or allow for heteroskedasticity in the VAR equations and not just
the proxy equation. Although the proxy falls short of the more demanding
first-stage benchmarks, SVAR-IV (WIRB) delivers essentially the same
inference as the conventional bootstrap without relying on the instrument
being strong, confirming the economic conclusions of \citet{Kanzig2021}.

The choice between LP-IV and SVAR-IV matters more. The LP-IV responses
fluctuate more across horizons, and their intervals are substantially
wider. This finding complements the bias comparisons of \citet{LewisMertens2026},
who recommend VARs over local projections when robustness to weak-instrument
bias is a priority. The next application examines how these comparisons
change with a considerably weaker instrument.

\subsection{The monetary policy shocks of \citet{BauerSwanson2023}}

\citet{BauerSwanson2023} construct a proxy for monetary policy shocks
from changes in Eurodollar futures rates around FOMC announcements.
For each announcement, they measure rate changes for the first four
quarterly contracts from 10 minutes before to 20 minutes after the
announcement. They take the first principal component of these changes
and scale it to have a unit effect on the rate of the fourth contract.
They then orthogonalize this surprise with respect to six variables
observed before the announcement: the latest nonfarm payrolls surprise,
employment growth over the previous year, three-month changes in stock
prices, in the slope of the yield curve and in commodity prices, and
the implied skewness of the ten-year Treasury yield. To construct
the monthly proxy, they sum the resulting residuals within each month
and assign zero to months without FOMC announcements. The updated
series runs from 1988M2 through 2023M12, and it has become a widely
used instrument in empirical work.

To trace the propagation of monetary policy shocks, \citet{BauerSwanson2023}
use SVAR-IV. Their VAR includes the log of industrial production,
the log of the CPI, the excess bond premium of \citet{GilchristZakrajsek2012},
and the end-of-month two-year Treasury yield. They estimate the VAR
with 12 lags using monthly data from 1973M1 through 2020M2. They construct
90 percent confidence bands using the wild bootstrap of \citet{MertensRavn2013},
which \citet{JentschLunsford2019} show to be invalid for proxy SVARs.
As a robustness check, they also report LP-IV (TSLS) estimates of
the impulse responses, with confidence bands that ignore first-stage
uncertainty.

We retain the specification of \citet{BauerSwanson2023} with one
change. We replace the end-of-month two-year Treasury yield with the
monthly average of the one-year Treasury yield, as in \citet{GertlerKaradi2015}.
All methods use monthly data from 1988M4 (to accommodate two lags
of the proxy in the proxy equation) through 2020M2, and include a
constant and $12$ lags of the four variables. We normalize the size
of the shock to raise the one-year yield by 25 basis points on impact.

The one-year yield strengthens the first stage. The homoskedastic
and heteroskedasticity-robust $F$-statistics rise from 1.8 and 1.4
with the two-year yield to 6.4 and 4.0 with the one-year yield. With
the two-year yield, the 90 percent TSLS, MBB, and WIRB bands include
zero at every horizon for industrial production, the CPI, and the
excess bond premium, and the AR confidence sets are unbounded at every
horizon. Even with the one-year yield, both $F$-statistics fall short
of their respective benchmarks in table \ref{tab:first_stage_F},
including the \citet{LewisMertens2026} threshold for a single impulse
response coefficient. This is consistent with the evidence in \citet{BauerSwanson2023},
who note that orthogonalizing the surprises with respect to macroeconomic
and financial news weakens the instrument. To strengthen it, they
also construct a broader series that includes the surprises around
speeches, press conferences, and congressional testimony by the Fed
Chair (see also \citealp{SwansonJayawickrema2025}, and, for the euro
area, \citealp{AltavillaGurkaynakKindLaeven2026}, and \citealp{IstrefiOdendahlSestieri2026}).
We use the series based on FOMC announcements alone, both because
the broader series is not yet publicly available and because the weaker
instrument provides a setting in which weak-instrument-robust inference
is particularly valuable.

\begin{figure}
\centerline{\includegraphics[scale=1.75]{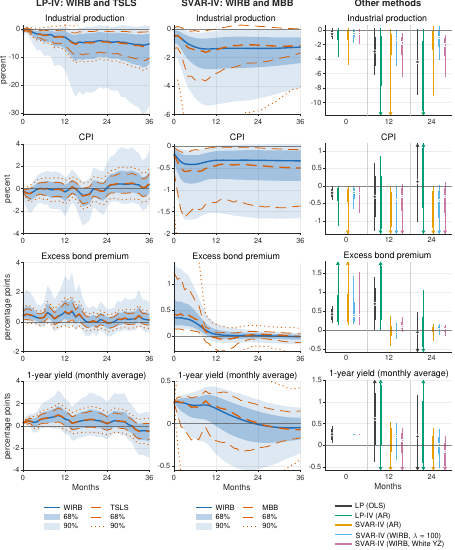}}

\caption{Impulse responses to a monetary policy shock that raises the one-year
Treasury yield (monthly average) by 25 basis points on impact, identified
using the proxy of \citet{BauerSwanson2023}. All methods are heteroskedasticity-robust,
except for the VAR block of SVAR-IV (WIRB), which is robust only in
the “White YZ” specification. Dark/light shading, dashed/dotted lines,
and thick/thin intervals indicate 68/90 percent coverage. Triangles
in the right panels indicate intervals extending beyond the axis limits.\label{fig:BS}}
\end{figure}

In the left column of figure \ref{fig:BS}, the LP-IV (WIRB) bands
are wider than the TSLS bands, especially at the 90 percent level,
as one would expect given the weakness of the instrument. The 90 percent
WIRB bands generally include zero. The middle column of the figure
shows that SVAR-IV yields smoother responses and substantially narrower
bands. The SVAR-IV (WIRB) responses show a significant contraction
in industrial production and a decline in prices. The SVAR-IV (WIRB)
bands are also narrower than the SVAR-IV (MBB) bands, whose validity
relies on a strong instrument. The right column shows that the AR
confidence sets are bounded at all three horizons and are generally
wider for LP-IV than for SVAR-IV at 12 and 24 months. Within SVAR-IV,
the 90 percent AR sets are 1.7 to 2.9 times as wide as the WIRB intervals,
even with a flat prior on the VAR coefficients ($\lambda=100$). This
gap illustrates the cost of uniform size control when the instrument
is weak but still informative.

\section{Concluding remarks\label{sec:Concluding-remarks}}

We have developed Bayesian methods for inference on the dynamic effects
of structural shocks identified using external instruments. Our approach
relies on a prior that allows the data to inform instrument strength,
so that posterior uncertainty appropriately reflects weak identification
when present. We show how to implement these methods in both LP-IV
and SVAR-IV models, and illustrate their performance through simulations
and empirical applications. They are particularly useful for causal
analysis in macroeconomics, where weak instruments are common and
Bayesian methods are attractive for handling richly parameterized
dynamic models.

While most macroeconomic applications rely on a single proxy for the
shock of interest, constructing additional proxies offers a natural
way to sharpen inference. We develop our framework to accommodate
multiple instruments, anticipating their growing importance in empirical
research and providing the tools to support this development.

A natural direction for future research is to extend the framework
to accommodate multiple policy interventions. This may be particularly
relevant for fiscal policy, which operates through several instruments,
and for monetary policy, which has increasingly relied on tools beyond
the short-term interest rate since the global financial crisis.

\appendix

\section{The pseudo-posterior of LP-IV coefficients under the WIR prior\label{sec:The-pseudo-posterior}}

This appendix derives the pseudo-posterior of $\theta_{i,h}$ with
an arbitrary number of proxies, $k$, and proves proposition \ref{prop:PseudoPost_k1}
as a special case. It also derives the approximation with strong proxies,
and describes the numerical implementation. To simplify the notation,
we write $\theta$ for $\theta_{i,h}$, and suppress the dependence
of all other objects on $i$ and $h$.

Let $T$ be the number of observations available at horizon $h$.
Let the $T\times1$ vectors $\tilde{y}_{1}$ and $\tilde{y}_{2}$,
and the $T\times k$ matrix $\tilde{z}$, collect the residuals from
OLS regressions of $y_{1,t}$, $y_{i,t+h}$ and $z_{t}$ on the controls,
$x_{t-1}$. By the Frisch--Waugh--Lovell theorem, the OLS coefficients
on $z_{t}$ in \eqref{eq:LP-IV-1st} and \eqref{eq:LP-IV-2nd} are
\[
\hat{\Pi}=\begin{pmatrix}\hat{\pi}_{1}\\
\hat{\pi}_{2}
\end{pmatrix}=\begin{pmatrix}Q^{-1}\tilde{z}'\tilde{y}_{1}\\
Q^{-1}\tilde{z}'\tilde{y}_{2}
\end{pmatrix},
\]
where, with a slight abuse of notation, $Q=\tilde{z}'\tilde{z}$ now
denotes the feasible counterpart of the matrix in \eqref{eq:WIRprior}.
Finally, let $b(\theta)=(1,\theta)'$, so that the population coefficients
corresponding to $\hat{\Pi}$ are 
\[
b(\theta)\otimes\pi=\begin{pmatrix}\pi\\
\theta\pi
\end{pmatrix}.
\]

\subsection{The pseudo-likelihood}

Let $\tilde{z}_{t}'$ denote the $t$-th row of $\tilde{z}$. Since
$\tilde{z}$ is orthogonal to the controls, the sampling error of
$\hat{\Pi}$ is 
\[
\hat{\Pi}-\begin{pmatrix}\pi\\
\theta\pi
\end{pmatrix}=\left(I_{2}\otimes Q^{-1}\right)\sum^{T}_{t=1}s_{t},\qquad s_{t}=\begin{pmatrix}\xi_{1,t}\\
\xi^{(h)}_{i,t+h}
\end{pmatrix}\otimes\tilde{z}_{t},
\]
where $s_{t}$ collects the products of the errors in \eqref{eq:LP-IV-1st}
and \eqref{eq:LP-IV-2nd} and the residualized proxies. Under standard
regularity conditions, a central limit theorem applies to the sum
of $s_{t}$, which justifies the Gaussian approximation in \eqref{eq:LP-IV-pseudolik}.
The covariance matrix of $\hat{\Pi}$ is estimated by 
\begin{equation}
\hat{V}=\left(I_{2}\otimes Q^{-1}\right)\hat{S}\left(I_{2}\otimes Q^{-1}\right),\label{eq:app_V}
\end{equation}
where $\hat{S}$ is an estimate of the variance of $\sum^{T}_{t=1}s_{t}$.
If $s_{t}$ is serially correlated, $\hat{S}$ is a HAC estimator.
If $s_{t}$ is serially uncorrelated, we can use the White estimator,
$\hat{S}=\sum^{T}_{t=1}\hat{s}_{t}\hat{s}_{t}'$, where $\hat{s}_{t}$
replaces the errors in $s_{t}$ with the OLS residuals. If the errors
are also homoskedastic, \eqref{eq:app_V} simplifies to $\hat{V}=\hat{\Omega}\otimes Q^{-1}$,
where $\hat{\Omega}$ is an estimate of the covariance matrix of $(\xi_{1,t},\xi^{(h)}_{i,t+h})'$.
In all cases, we multiply $\hat{V}$ by $T/(T-k-K)$, where $K$ is
the number of controls, including the constant. This degrees-of-freedom
correction accounts for the fact that the OLS residuals are on average
smaller than the errors. We recommend using it, because LPs typically
include many controls.\footnote{The same correction applies to LP-IV (AR). For LP-IV (TSLS), the correction
is $T/(T-1-K)$, because the second stage has a single regressor besides
the controls, $y_{1,t}$.} 

Treating $\hat{V}$ as known, and assuming that it is positive definite,
the pseudo-likelihood is 
\begin{equation}
p(\hat{\Pi}\mid\pi,\theta)\propto\exp\left\{ -\frac{1}{2}\left(\hat{\Pi}-b(\theta)\otimes\pi\right)'\hat{V}^{-1}\left(\hat{\Pi}-b(\theta)\otimes\pi\right)\right\} .\label{eq:app_pl}
\end{equation}
Here and in what follows, we suppress the conditioning on $\hat{V}$
and $Q$ to simplify the notation.

\subsection{The pseudo-posterior}

For given $V_{\xi,11}$ and $Q$, the WIR prior in \eqref{eq:WIRprior}
with $m=1$ is flat in $\theta$, and proportional to $(\pi'Q\pi)^{(2-k)/2}$.
Combining it with the pseudo-likelihood in \eqref{eq:app_pl} gives
the joint pseudo-posterior 
\begin{equation}
p(\pi,\theta\mid\hat{\Pi})\propto\left(\pi'Q\pi\right)^{(2-k)/2}\exp\left\{ -\frac{1}{2}\left(\hat{\Pi}-b(\theta)\otimes\pi\right)'\hat{V}^{-1}\left(\hat{\Pi}-b(\theta)\otimes\pi\right)\right\} .\label{eq:app_post}
\end{equation}
The pseudo-posterior of $\theta$ is obtained by integrating out $\pi$.
The following proposition generalizes proposition \ref{prop:PseudoPost_k1}
to an arbitrary number of proxies. 
\begin{prop}
\label{prop:PseudoPost_allk}Under the WIR prior, the pseudo-posterior
density of $\theta$ is 
\[
p(\theta\mid\hat{\Pi})\propto\begin{cases}
{\displaystyle \frac{1}{b'\hat{V}^{-1}b}\,{}_{1}F_{1}\left(1;\frac{1}{2};\frac{(b'\hat{V}^{-1}\hat{\Pi})^{2}}{2b'\hat{V}^{-1}b}\right),} & k=1,\\[1.2em]
{\displaystyle \phi\left(\hat{\pi}_{2}-\theta\hat{\pi}_{1};0,\hat{\Lambda}(\theta)\right),} & k=2,\\[1.2em]
{\displaystyle \int^{\infty}_{0}\phi\left(\hat{\Pi};0,\hat{V}+\tau bb'\otimes Q^{-1}\right)d\tau,} & k>2,
\end{cases}
\]
where $b=b(\theta)$, $_{1}F_{1}$ is the confluent hypergeometric
function, $\phi(\cdot;0,\Sigma)$ is the density of a Gaussian random
vector with mean zero and covariance matrix $\Sigma$, and $\hat{\Lambda}(\theta)$
is the covariance matrix of $\hat{\pi}_{2}-\theta\hat{\pi}_{1}$ implied
by $\hat{V}$. For $k=1$, this is the distribution of the ratio of
the second to the first element of a Gaussian random vector with mean
$\hat{\Pi}$ and covariance matrix $\hat{V}$. 
\end{prop}
\begin{proof}
\emph{One proxy.} The WIR prior is proportional to $|\pi|$, which
is the Jacobian of the transformation from $(\pi,\theta)$ to the
reduced-form coefficients, $(\pi,\theta\pi)$. The prior is therefore
flat in these coefficients, and their pseudo-posterior is Gaussian
with mean $\hat{\Pi}$ and covariance matrix $\hat{V}$. Since $\theta$
is the ratio of the second coefficient to the first, this proves the
last statement of the proposition. To derive the density, let $d=b'\hat{V}^{-1}b$
and $\tilde{\pi}=b'\hat{V}^{-1}\hat{\Pi}/d$. Completing the square
in \eqref{eq:app_post} and integrating out $\pi$ gives 
\[
p(\theta\mid\hat{\Pi})\propto\exp\left\{ \frac{d\tilde{\pi}^{2}}{2}\right\} \int^{\infty}_{-\infty}|\pi|\exp\left\{ -\frac{d(\pi-\tilde{\pi})^{2}}{2}\right\} d\pi=\frac{2}{d}\,{}_{1}F_{1}\left(1;\frac{1}{2};\frac{d\tilde{\pi}^{2}}{2}\right),
\]
where the equality follows from the formula for the mean of the absolute
value of a Gaussian random variable.

\emph{Two proxies.} The WIR prior is flat in $\pi$. The pseudo-likelihood
is the product of the density of $\hat{\pi}_{2}-\theta\hat{\pi}_{1}$
and the conditional density of $\hat{\pi}_{1}$ given $\hat{\pi}_{2}-\theta\hat{\pi}_{1}$.
The first does not depend on $\pi$, because $\hat{\pi}_{2}-\theta\hat{\pi}_{1}$
has mean zero. The second is Gaussian, and depends on $\pi$ only
through its mean, which is equal to $\pi$ plus a term that does not
depend on $\pi$. Its integral with respect to $\pi$ is therefore
equal to one, and we are left with the density of $\hat{\pi}_{2}-\theta\hat{\pi}_{1}$.

\emph{More than two proxies.} The WIR prior is a mixture of Gaussian
densities,
\[
\left(\pi'Q\pi\right)^{(2-k)/2}\propto\int^{\infty}_{0}\phi\left(\pi;0,\tau Q^{-1}\right)d\tau.
\]
Given $\tau$ and $\theta$, the vector $b\otimes\pi$ is therefore
Gaussian with mean zero and covariance matrix $\tau bb'\otimes Q^{-1}$.
Since $\hat{\Pi}$ is the sum of this vector and an independent Gaussian
error with covariance matrix $\hat{V}$, integrating out $\pi$ gives
$\hat{\Pi}\mid\tau,\theta\sim N(0,\hat{V}+\tau bb'\otimes Q^{-1})$.
Integrating over $\tau$ completes the proof. 
\end{proof}

\subsection{Strong proxies}

Suppose that the proxies are strong, in the sense that $\pi\neq0$
is fixed as $T$ grows. The pseudo-posterior of $(\pi,\theta)$ then
concentrates in a small region around the true values, in which the
WIR prior and $\hat{\Lambda}(\theta)$ are approximately constant.
With a flat prior on $\pi$, the expression for $k=2$ in proposition
\ref{prop:PseudoPost_allk} holds for any $k$. Replacing $\hat{\Lambda}(\theta)$
with its value at the TSLS estimate of $\theta$, denoted by $\hat{\Lambda}$,
we obtain 
\[
p(\theta\mid\hat{\Pi})\overset{a}{\propto}\exp\left\{ -\frac{1}{2}\left(\hat{\pi}_{2}-\theta\hat{\pi}_{1}\right)'\hat{\Lambda}^{-1}\left(\hat{\pi}_{2}-\theta\hat{\pi}_{1}\right)\right\} .
\]
Since the exponent is quadratic in $\theta$, the pseudo-posterior
is approximately normal: 
\[
\theta\mid\hat{\Pi}\overset{a}{\sim}N\left(\hat{\theta},\,(\hat{\pi}_{1}'\hat{\Lambda}^{-1}\hat{\pi}_{1})^{-1}\right),\qquad\hat{\theta}=\frac{\hat{\pi}_{1}'\hat{\Lambda}^{-1}\hat{\pi}_{2}}{\hat{\pi}_{1}'\hat{\Lambda}^{-1}\hat{\pi}_{1}}.
\]

With a single proxy, $\hat{\theta}=\hat{\pi}_{2}/\hat{\pi}_{1}$ is
the TSLS estimator, and $\hat{\Lambda}/\hat{\pi}^{2}_{1}$ is its
robust delta-method variance, as stated in section \ref{sec:Robust-LP-IV}.
With multiple proxies, $\hat{\theta}$ is an efficient GMM estimator.
It coincides with TSLS when $\hat{V}$ is the homoskedastic estimator,
because $\hat{\Lambda}$ is then proportional to $Q^{-1}$.

\subsection{Numerical implementation}

We compute the median and the other quantiles of the pseudo-posterior
by evaluating its density on a grid. A grid for $\theta$ would have
to be truncated, because the tails of the density decay slowly, at
rate $\theta^{-2}$. We avoid this truncation with a change of variables
that maps $\theta$ into a bounded interval.

Let $f$ and $F$ denote the density and the distribution function
of a Cauchy distribution, and define $u=F(\theta)$, which takes values
between zero and one. The density of $u$ is 
\[
p(u\mid\hat{\Pi})\propto\frac{p(\theta\mid\hat{\Pi})}{f(\theta)},\qquad\theta=F^{-1}(u).
\]
It is bounded, because $f$ has the same tails as the pseudo-posterior.
We evaluate it on an equally spaced grid between zero and one, cumulate
it to compute the quantiles of $u$, and apply $F^{-1}$ to obtain
the quantiles of $\theta$.

This procedure is valid for any location and scale of the Cauchy distribution.
With a single proxy, a convenient choice is $\hat{V}_{12}/\hat{V}_{11}$
and $|\hat{V}|^{1/2}/\hat{V}_{11}$, where $\hat{V}_{rs}$ is the
$(r,s)$ element of $\hat{V}$. In this case, $f(\theta)\propto1/(b'\hat{V}^{-1}b)$,
which cancels the first factor of the density in proposition \ref{prop:PseudoPost_allk},
so that only the hypergeometric function remains to be evaluated.
With several proxies, we use the same formulas, with $\hat{V}$ replaced
by the $2\times2$ matrix with elements $\mathrm{tr}(\hat{V}_{rs}Q)/k$,
where $\hat{V}_{rs}$ is now the $(r,s)$ block of $\hat{V}$, of
size $k\times k$. With more than two proxies, we compute the integral
in proposition \ref{prop:PseudoPost_allk} numerically for each value
of $\theta$, using the trapezoidal rule in $\log\tau$.

\section{Proof of proposition \ref{prop:WIR_ME}\label{app:proof_WIR_ME}}

The prior density of $\left(\beta,\pi,V_{\zeta},V_{\xi}\right)$ in
proposition \ref{prop:WIR_ME} is 
\begin{equation}
p(\beta,\pi,V_{\zeta},V_{\xi})\propto(\pi'V_{\zeta}\pi)^{(n-k)/2}\,|V_{\zeta}|^{-(d+k+1)/2}\,|V_{\xi}|^{-(d+n+3)/2}\exp\left\{ -\tfrac{1}{2}\operatorname{tr}(SV^{-1}_{\xi})\right\} .\label{eq:app_prior_IV}
\end{equation}
Since $\delta_{1}=1$, the free parameters in $\delta$ are $\delta_{2:k}=(\delta_{2},\ldots,\delta_{k})'$.
We need to show that \eqref{eq:app_prior_IV} is equivalent to 
\begin{equation}
p(V_{u},\gamma,\delta_{2:k},V_{r})\propto\Phi^{-(n-k)/2}\,|V_{r}|^{-(d+k+3)/2}\,|V_{u}|^{-(d+n+1)/2}\exp\left\{ -\tfrac{1}{2}\operatorname{tr}(SV^{-1}_{u})-\tfrac{1}{2}\gamma'S\gamma/\Phi\right\} ,\label{eq:app_prior_ME}
\end{equation}
and that \eqref{eq:app_prior_ME} factors as in the proposition. Let
$a=V_{\zeta}\pi$ and $v=V_{u}\gamma$. We restrict attention to the
set where $a_{1}\neq0$, whose complement has measure zero.

\paragraph{Step 1: a common parameterization.}

Let $\Omega$ be the covariance matrix of the innovations in $(z_{t}',y_{t}')'$,
with blocks $\Omega_{zz}$, $\Omega_{yz}=\Omega_{zy}'$ and $\Omega_{yy}$.
By \eqref{eq:VARsystem} and \eqref{eq:MErep}, 
\[
\Omega_{zz}=V_{\zeta}=V_{r}+(\gamma'V_{u}\gamma)\,\delta\delta',\qquad\Omega_{yz}=\theta_{0}a'=v\delta',\qquad\Omega_{yy}=V_{\xi}+(\pi'V_{\zeta}\pi)\,\theta_{0}\theta_{0}'=V_{u}.
\]
Since $\theta_{1,0}=\delta_{1}=1$, comparing the first column and
the first row of $\Omega_{yz}$ gives $v=a_{1}\theta_{0}$, $a=v_{1}\delta$
and $v_{1}=a_{1}$. Both parameterizations are one-to-one with $\Omega$,
so we can change variables through $\Omega$, describing its rank-one
block $\Omega_{yz}$ by $(\beta,a)$ in one case and by $(v,\delta_{2:k})$
in the other.

\paragraph{Step 2: Jacobians.}

The map $(\beta,\pi,V_{\zeta},V_{\xi})\mapsto(\beta,a,\Omega_{zz},\Omega_{yy})$
is block triangular: $\Omega_{zz}=V_{\zeta}$, $a=V_{\zeta}\pi$ with
$\partial a/\partial\pi'=V_{\zeta}$, and $\Omega_{yy}$ equals $V_{\xi}$
plus a function of the other arguments. The map $(V_{u},\gamma,\delta_{2:k},V_{r})\mapsto(\Omega_{yy},v,\delta_{2:k},\Omega_{zz})$
is block triangular in the same way, with $\partial v/\partial\gamma'=V_{u}$.
Hence 
\begin{align*}
d\beta\,da\,d\Omega_{zz}\,d\Omega_{yy} & =|V_{\zeta}|\,d\beta\,d\pi\,dV_{\zeta}\,dV_{\xi},\\
dv\,d\delta_{2:k}\,d\Omega_{zz}\,d\Omega_{yy} & =|V_{u}|\,dV_{u}\,d\gamma\,d\delta_{2:k}\,dV_{r}.
\end{align*}
Finally, the map $(a_{1},\beta,a_{2:k})\mapsto(v_{1},v_{2:n},\delta_{2:k})$,
with $v_{1}=a_{1}$, $v_{2:n}=a_{1}\beta$ and $\delta_{2:k}=a_{2:k}/a_{1}$,
is triangular with diagonal blocks $1$, $a_{1}I_{n-1}$ and $a^{-1}_{1}I_{k-1}$,
so that $dv\,d\delta_{2:k}=|a_{1}|^{n-k}\,d\beta\,da$. Combining,
\begin{equation}
d\beta\,d\pi\,dV_{\zeta}\,dV_{\xi}=\frac{|V_{u}|}{|V_{\zeta}|}\,|a_{1}|^{k-n}\,dV_{u}\,d\gamma\,d\delta_{2:k}\,dV_{r}.\label{eq:app_jac}
\end{equation}

\paragraph{Step 3: the parameters of \eqref{eq:VARsystem} in terms of those
of \eqref{eq:MErep}.}

Let $\kappa=1+\gamma'V_{u}\gamma/\Phi$. Since $\delta'V^{-1}_{r}\delta=\Phi^{-1}$,
the matrix determinant lemma and the Sherman--Morrison formula applied
to $V_{\zeta}=V_{r}+(\gamma'V_{u}\gamma)\,\delta\delta'$ give 
\[
|V_{\zeta}|=\kappa\,|V_{r}|,\qquad\delta'V^{-1}_{\zeta}\delta=\frac{1}{\kappa\Phi},
\]
so that $\pi'V_{\zeta}\pi=a'V^{-1}_{\zeta}a=a^{2}_{1}/(\kappa\Phi)$.
Since $\theta_{0}=v/a_{1}$, $V_{\xi}=V_{u}-(\pi'V_{\zeta}\pi)\,\theta_{0}\theta_{0}'=V_{u}-V_{u}\gamma\gamma'V_{u}/(\kappa\Phi)$,
and the same two results give 
\[
|V_{\xi}|=\frac{|V_{u}|}{\kappa},\qquad V^{-1}_{\xi}=V^{-1}_{u}+\frac{\gamma\gamma'}{\Phi}.
\]

\paragraph{Step 4: the implied prior.}

By \eqref{eq:app_jac}, the prior implied by \eqref{eq:app_prior_IV}
on $(V_{u},\gamma,\delta_{2:k},V_{r})$ is \eqref{eq:app_prior_IV}
multiplied by $|V_{u}|\,|V_{\zeta}|^{-1}|a_{1}|^{k-n}$. By Step 3,
\begin{align*}
(\pi'V_{\zeta}\pi)^{(n-k)/2} & =|a_{1}|^{n-k}\,\Phi^{-(n-k)/2}\,\kappa^{-(n-k)/2},\\
|V_{\zeta}|^{-(d+k+1)/2}\,|V_{\zeta}|^{-1} & =|V_{r}|^{-(d+k+3)/2}\,\kappa^{-(d+k+3)/2},\\
|V_{\xi}|^{-(d+n+3)/2}\,|V_{u}| & =|V_{u}|^{-(d+n+1)/2}\,\kappa^{(d+n+3)/2},\\
\operatorname{tr}(SV^{-1}_{\xi}) & =\operatorname{tr}(SV^{-1}_{u})+\gamma'S\gamma/\Phi.
\end{align*}
The powers of $|a_{1}|$ cancel and those of $\kappa$ sum to zero,
which gives \eqref{eq:app_prior_ME}. Since the map is one-to-one,
the converse also holds.

\paragraph{Step 5: the factorization.}

The kernel in \eqref{eq:app_prior_ME} is the product of 
\[
|V_{u}|^{-(d+n+1)/2}e^{-\frac{1}{2}\operatorname{tr}(SV^{-1}_{u})},\qquad\Phi^{-n/2}e^{-\frac{1}{2}\gamma'S\gamma/\Phi},\qquad|V_{r}|^{-1/2}\Phi^{k/2},\qquad|V_{r}|^{-(d+k+2)/2}.
\]
The first factor is the kernel of $\mathcal{IW}(S,d)$, which gives
item 1. Given $(\delta,V_{r})$, the second is proportional to the
$N(0,\Phi S^{-1})$ density of $\gamma$, which gives item 2. The
third is proportional to the density of $\delta_{2:k}$ in item 3,
as shown below, and the fourth gives item 4. None of the constants
of proportionality depends on the parameters. For item 3, let $x\sim N(0,V_{r})$
and write $x=s\delta$, with $s=x_{1}$. The Jacobian of $x\mapsto(s,\delta_{2:k})$
is $|s|^{k-1}$, and $x'V^{-1}_{r}x=s^{2}/\Phi$. Integrating out
$s$, the density of $\delta_{2:k}=(x_{2},\ldots,x_{k})'/x_{1}$ is
proportional to 
\[
|V_{r}|^{-1/2}\int^{\infty}_{-\infty}e^{-s^{2}/(2\Phi)}\,|s|^{k-1}\,ds\propto|V_{r}|^{-1/2}\,\Phi^{k/2},
\]
where the last step follows from the change of variables $s\mapsto s/\Phi^{1/2}$.
With $k=1$, $\delta=1$ and $\Phi=V_{r}$, so that the third factor
equals one. $\blacksquare$

\section{Additional simulation results\label{sec:Additional-simulation-results}}

This appendix complements section \ref{sec:Simulation-evidence} with
simulation results for inflation and the one-year interest rate, the
two additional observables in the estimated LP-IV and SVAR-IV models,
and extends the analysis to multiple proxies.

\begin{figure}[p]
\centerline{\includegraphics[scale=1.5]{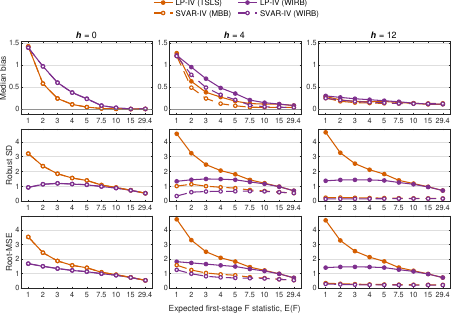}}

\caption{Median bias (top row), robust standard deviation (middle row), and
robust root mean squared error (RMSE, bottom row) of estimated impulse
responses of \textcolor{Red}{inflation} at horizons of $0$, $4$,
and $12$ quarters. On impact, the LP-IV (TSLS) and SVAR-IV (MBB)
estimates coincide.\label{fig:C12}}
\end{figure}

\begin{figure}[p]
\centerline{\includegraphics[scale=1.5]{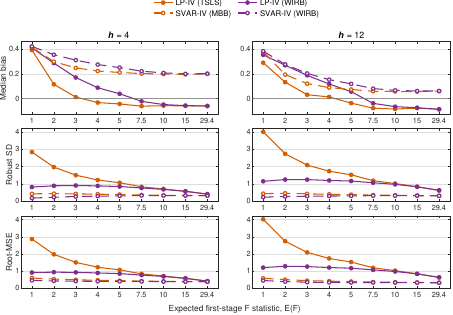}}

\caption{Median bias (top row), robust standard deviation (middle row), and
robust root mean squared error (RMSE, bottom row) of estimated impulse
responses of the \textcolor{Red}{one-year interest rate} at horizons
of $4$ and $12$ quarters.\label{fig:C13}}
\end{figure}

The results for inflation and the interest rate are organized in the
same way as those for GDP in the main text. Since the impact response
of the one-year rate is normalized to one, the corresponding figures
show only horizons of four and twelve quarters. Figures \ref{fig:C12}
and \ref{fig:C13} report median bias, robust standard deviation,
and robust RMSE of the estimated impulse responses. They reinforce
the main findings for GDP: VARs have lower RMSE than LPs, especially
at horizons of four and twelve quarters, primarily because of their lower
variance. With stronger instruments, VAR estimates of the interest
rate response remain biased at four quarters, but this bias is not
large enough to offset their advantage in variance.

\begin{figure}[p]
\centerline{\includegraphics[scale=1.5]{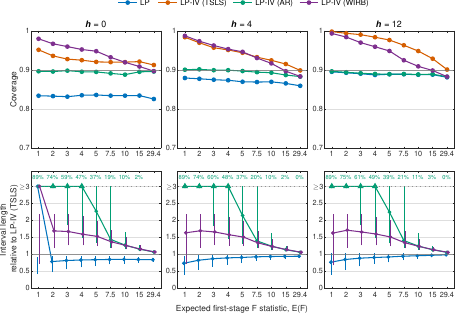}}

\caption{Coverage rates (top row) and lengths of confidence and credible intervals
(bottom row) for the impulse responses of \textcolor{Red}{inflation}
at horizons of $0$, $4$, and $12$ quarters, using different \textcolor{Red}{LP-IV}
methods. In the bottom panels, the vertical lines represent the interquartile
range of interval lengths, and the percentages indicate the share
of simulations with unbounded AR confidence sets.\label{fig:C22}}
\end{figure}

\begin{figure}[p]
\centerline{\includegraphics[scale=1.5]{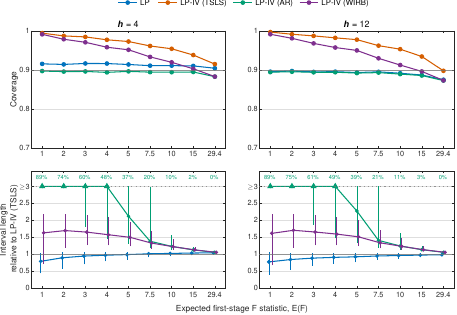}}

\caption{Coverage rates (top row) and lengths of confidence and credible intervals
(bottom row) for the impulse responses of the \textcolor{Red}{one-year
interest rate} at horizons of $4$ and $12$ quarters, using different
\textcolor{Red}{LP-IV} methods. In the bottom panels, the vertical
lines represent the interquartile range of interval lengths, and the
percentages indicate the share of simulations with unbounded AR confidence
sets.\label{fig:C23}}
\end{figure}

Figures \ref{fig:C22} and \ref{fig:C23} report the coverage and
length of LP-IV intervals for inflation and the one-year interest
rate. The most notable difference from the GDP results in the main
text is that conventional LP-IV (TSLS) intervals show no undercoverage
for inflation, even on impact, or for the interest rate, suggesting
that endogeneity is less pronounced than for GDP. This finding is
consistent with \citet{AngristKolesar2024}, who argue that, with
a single instrument, conventional TSLS inference often remains reliable
unless endogeneity is extreme. However, in empirical applications
where the data-generating process is unknown, it is difficult to assess
whether this is the case, making robust inference a safer choice.

\begin{figure}[p]
\centerline{\includegraphics[scale=1.5]{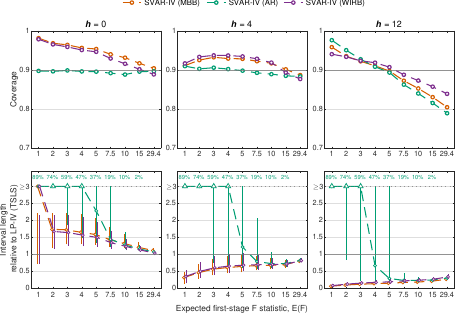}}

\caption{Coverage rates (top row) and lengths of confidence and credible intervals
(bottom row) for the impulse responses of \textcolor{Red}{inflation}
at horizons of $0$, $4$, and $12$ quarters, using different \textcolor{Red}{SVAR-IV}
methods. In the bottom panels, the vertical lines represent the interquartile
range of interval lengths, and the percentages indicate the share
of simulations with unbounded AR confidence sets.\label{fig:C32}}
\end{figure}

\begin{figure}[p]
\centerline{\includegraphics[scale=1.5]{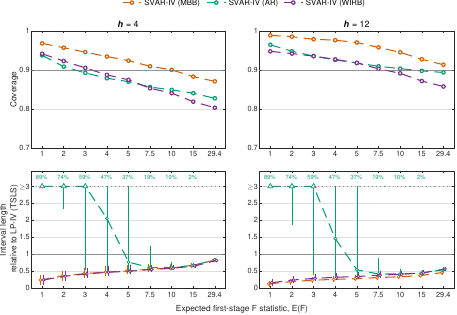}}

\caption{Coverage rates (top row) and lengths of confidence and credible intervals
(bottom row) for the impulse responses of the \textcolor{Red}{one-year
interest rate} at horizons of $4$ and $12$ quarters, using different
\textcolor{Red}{SVAR-IV} methods. In the bottom panels, the vertical
lines represent the interquartile range of interval lengths, and the
percentages indicate the share of simulations with unbounded AR confidence
sets.\label{fig:C33}}
\end{figure}

Figures \ref{fig:C32} and \ref{fig:C33} report the coverage and
length of SVAR-IV intervals. The results confirm the tendency of VAR-based
inference to undercover at longer horizons with strong instruments.
For the interest rate, however, undercoverage is more pervasive than
for GDP: It also occurs at four quarters, persists with moderately
weak instruments, and disappears only when instruments become very
weak and intervals widen substantially.

\begin{figure}[p]
\centerline{\includegraphics[scale=1.5]{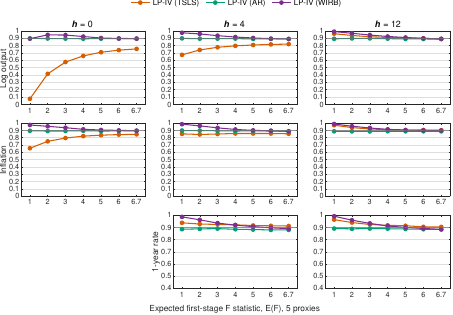}}

\caption{Coverage rates of confidence and credible intervals for the impulse
responses of GDP (top row), inflation (middle row), and the one-year
interest rate (bottom row) at horizons of $0$, $4$, and $12$ quarters,
using different \textcolor{Red}{LP-IV} methods with five proxies.
The impact response of the one-year rate is normalized to one and
is therefore not shown. Empty AR confidence sets, which can occur
with multiple proxies, count as not containing the true response.\label{fig:LPcoverage_k5}}
\end{figure}

\begin{figure}[p]
\centerline{\includegraphics[scale=1.5]{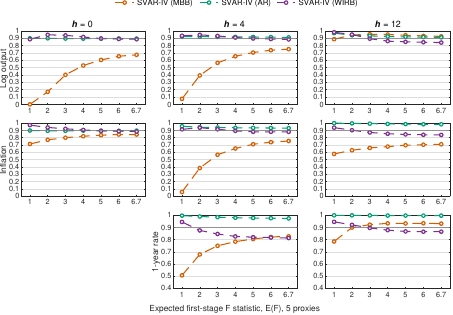}}

\caption{Coverage rates of confidence and credible intervals for the impulse
responses of GDP (top row), inflation (middle row), and the one-year
interest rate (bottom row) at horizons of $0$, $4$, and $12$ quarters,
using different \textcolor{Red}{SVAR-IV} methods with five proxies.
The impact response of the one-year rate is normalized to one and
is therefore not shown. Empty AR confidence sets, which can occur
with multiple proxies, count as not containing the true response.\label{fig:SVARcoverage_k5}}
\end{figure}

Finally, figures \ref{fig:LPcoverage_k5} and \ref{fig:SVARcoverage_k5}
report the coverage of LP-IV and SVAR-IV intervals for all three variables---GDP,
inflation and the one-year interest rate---in a model with \emph{five}
proxies. Each proxy is constructed as in the single-proxy case, with
independent measurement errors and a common $R^{2}$. With $k$ proxies,
the expected first-stage $F$-statistic is $E(F)\simeq1+\mu^{2}/k$,
and $\mu^{2}$ cannot exceed its value with a single perfect proxy,
$(T-K)s/(1-s)\simeq28.4$. This is because even perfectly measured
proxies explain only the share $s$ of the variance of the one-year
rate, as mentioned in section \ref{sec:Simulation-evidence}. With
five proxies, $E(F)$ therefore cannot exceed about $6.7$, even as
the $R^{2}$ of each proxy approaches one. We choose the values of
$R^{2}$ that give $E(F)$ equal to 1, 2, 3, 4, 5, and 6, and add
a final point with $R^{2}=0.99$, where $E(F)\simeq6.7$.

The results in figures \ref{fig:LPcoverage_k5} and \ref{fig:SVARcoverage_k5}
highlight the sharp deterioration in coverage for non-robust methods.
Thus, even if conventional inference is acceptable with a single proxy
when endogeneity is not extreme (\citealp{AngristKolesar2024}), it
is not a viable option with multiple weak proxies.

SVAR-IV (AR), instead, is conservative beyond impact, where the VAR
coefficients enter its test statistic. The statistic accounts for
their estimation error through a delta-method term evaluated at the
estimated covariances between the VAR forecast errors and the proxies.
With $k$ proxies of the same shock, $k-1$ linear combinations of
the proxies are uncorrelated with the forecast errors, so their estimated
covariances are pure sampling noise, and the delta-method term overstates
the variance of the statistic. This term vanishes asymptotically,
but in samples of this size it remains large at longer horizons, where
the propagation implied by the VAR is imprecisely estimated relative
to its size.

\clearpage

\clearpage

\clearpage

\clearpage

\clearpage

{\small\bibliographystyle{ecta}
\phantomsection\addcontentsline{toc}{section}{\refname}\bibliography{bibliographyDCA}
}{\small\par}
\end{document}